%% file: non-expressivity.tex
\documentclass[a4paper,10pt]{article}

\usepackage[T1]{fontenc}
\usepackage[utf8]{inputenc} 
\usepackage{microtype}
\usepackage{lmodern}
\usepackage{setspace}
\usepackage[
  a4paper,
  left=2.5cm,
  right=2.5cm,
  top=2cm,
  bottom=2cm
]{geometry}

\usepackage{amsmath,amssymb,amsthm}
\usepackage{mathtools}
\usepackage{bm}
\usepackage{dsfont}
\usepackage[bbgreekl]{mathbbol}
\usepackage{siunitx}
\usepackage{xcolor}

\usepackage{array}
\usepackage{booktabs}
\usepackage{multirow}
\usepackage{tabularx}
\usepackage{enumitem}
\newcolumntype{M}[1]{>{\raggedleft\arraybackslash}m{#1}}

\usepackage{graphicx}
\usepackage[export]{adjustbox}
\usepackage{wrapfig}
\usepackage{afterpage}
\usepackage{algorithm}
\usepackage{algpseudocode}
\usepackage[labelformat=simple]{subcaption} 

\usepackage{tikz}
\usetikzlibrary{
  3d,
  arrows.meta,
  calc,
  decorations.markings,
  decorations.pathmorphing,
  decorations.pathreplacing,
  hobby,
  intersections,
  matrix,
  patterns,
  positioning,
  shapes,
  spy
}
\usepackage{pgfplots}
\usepackage{pgfplotstable}
\usepgfplotslibrary{
  fillbetween,
  groupplots,
  patchplots,
  polar,
  units
}
\pgfplotsset{
  compat=1.18,
  samples=1000,
  every axis/.append style={
    font=\large,
    line width=1pt,
    tick style={line width=0.8pt}
  }
}

\usepackage{cite}
\usepackage[hidelinks]{hyperref}
\usepackage{hypcap}

\input{commands.tex}

\makeatletter

\newcommand{\XXint}[3]{{%
  \setbox0=\hbox{$#1{#2#3}{\int}$}%
  \vcenter{\hbox{$#2#3$}}\kern-.5\wd0
}}

\makeatother

\newcommand{\GLp}{\textrm{GL}_+(3)}
\newcommand{\SO}{\textrm{SO}(3)}
\newcommand{\symmetrygroup}{\textrm{H}}
\newcommand{\cof}{\operatorname{cof}}

\theoremstyle{plain}
\newtheorem{thm}{Theorem}[section]
\newtheorem{lem}[thm]{Lemma}
\newtheorem{prop}[thm]{Proposition}
\newtheorem{cor}[thm]{Corollary}

\theoremstyle{definition}

\theoremstyle{remark}

\numberwithin{equation}{section}

\usepackage{authblk}
\title{Explicit criteria for non-expressivity\\ in invariant-based polyconvex hyperelasticity}
\author[1,2,3]{Matti Schneider\thanks{Correspondence: \texttt{matti.schneider@uni-due.de}}}
\affil[1]{Institute of Engineering Mathematics, University of Duisburg--Essen, Essen, Germany}
\affil[2]{Center for Nanointegration Duisburg--Essen (CENIDE), Duisburg--Essen, Germany}
\affil[3]{Fraunhofer Institute for Industrial Mathematics ITWM, Kaiserslautern, Germany}
\date{\today}

\begin{document}
\maketitle

\begin{abstract}
\noindent
Invariant-based constructions guarantee polyconvexity by composing prescribed polyconvex coordinates with a convex isotone outer function. This architecture provides a sufficient construction of objective, material-symmetric, and polyconvex energies, but its expressivity, that is, whether it can approximate every energy in this target class, is less evident.\\ 
Orbit-separating invariant systems permit arbitrary invariant energies to factor through the invariants. However, deciding whether a given energy admits such a convex isotone factorization through a given invariant system is difficult, because the space of admissible outer functions is infinite-dimensional. Moreover, the outer function need not be unique.\\ 
The present work develops explicit finite-dimensional conditions which reveal non-expressivity of a given invariant system. The underlying idea is to exploit isotonicity and convexity to derive a Jensen-type inequality which every admissible outer factorization must satisfy. A violation of this inequality excludes every convex isotone factorization and yields a positive lower bound for the compact-uniform approximation error.\\ 
We apply these conditions to classical invariant systems and several recent neural network architectures for constitutive modeling in hyperelasticity and obtain explicit witnesses of non-expressivity.
\end{abstract}

 

\newpage

\section{Introduction}
\label{sec:intro}

Neural constitutive modeling has reached a stage at which architectures must be assessed not only by the material responses they reproduce, but also by the responses they exclude. A discrepancy between a calibrated model and an observed response may result from insufficient or non-identifying data, inadequate network capacity, unsuccessful optimization, or an intrinsic restriction of the architecture. The first three causes may, in principle, be addressed by improved experiments, larger models, or more effective training. The last cause persists independently of these choices. We call this situation an \emph{intrinsic learning gap}: There exist an admissible strain-energy function, a compact deformation set, and a positive error threshold which no realization of the architecture reaches. This work establishes such gaps for several classical invariant systems and published polyconvex neural constitutive architectures.\\
The question arises from the rapid development of neural constitutive models. Early approaches learned stress--strain relations from experimental observations, sparse displacement data, or molecular simulations without prescribing a fixed analytical constitutive equation~\cite{GhaboussiGarrettWu1991MaterialBehavior,WangEtAl2018NeuralMaterial,ChungImCho2021MDHyperelasticity}. Energy-based formulations incorporated microstructural descriptors, Sobolev training, transfer learning, tangent information, crystal symmetry, and invariant reduction into hyperelastic potentials~\cite{VlassisMaSun2020GeometricLearning,VlassisEtAl2022MonoclinicHyperelasticity,KalinaEtAl2022AutomatedHyperelasticity}. These models demonstrated substantial constitutive flexibility, although polyconvexity was not generally enforced for every admissible realization.\\
Physical structure was also incorporated beyond hyperelasticity. Thermodynamics-based networks represented free energy, dissipation, stress, and internal-variable evolution, while related formulations identified elastoplastic energy, yield, flow, and hardening structures or replaced iterative local constitutive updates~\cite{MasiEtAl2021ThermodynamicsANN,VlassisSun2021SobolevPlasticity,RezaeiEtAl2024COMMPINN}. Constitutive artificial neural networks encoded established kinematic, energetic, and material structure in their inputs, activation functions, and topology and supported automated model discovery~\cite{LinkaEtAl2021CANN,LinkaKuhl2023AutomatedDiscovery}. Trainable generalized invariants subsequently made the inner representation itself part of the constitutive identification problem~\cite{MartonovaGorielyKuhl2026GeneralizedInvariants}. Dornheim et al.~\cite{DornheimEtAl2024ConstitutiveModeling} reviewed this progression from neural function approximation toward physically structured constitutive models.\\
Full-field methods addressed a different part of the modeling problem. Local material data and strain-energy fields were reconstructed from measured kinematics and equilibrium, and suitable parametrizations admitted unique identification under explicit conditions~\cite{LeygueEtAl2018MaterialResponse,CostecaldeEtAl2023HyperelasticIdentification,PerottiEtAl2017UniqueIdentification}. Neural potentials were calibrated from experimental displacement and force fields, reconstructed finite-strain data, or parametric physics-informed surrogates~\cite{JailinEtAl2024ExperimentalPANN,LindenEtAl2025DualStageIdentification,AntonEtAl2025FullFieldCalibration}. Ta{\c{c}} et al.~\cite{TacEtAl2026InverseCharacterization} combined local neural ODE material laws with a hyper-network to identify spatially heterogeneous constitutive behavior. These methods concerned experimental information and inverse identification, not density of the selected architecture in the admissible target class.\\
Model-free data-driven mechanics bypassed a reusable constitutive function and operated directly on material datasets subject to compatibility and equilibrium~\cite{KirchdoerferOrtiz2016DataDrivenMechanics}. Comparisons with model-based neural methods revealed different trade-offs in data processing, generalization, repeated online use, and computational cost~\cite{StoeckerEtAl2024DataDrivenComparison,ZlaticEtAl2024DataDrivenComparison}. An intrinsic learning gap is distinct from these identification effects. It remains present when the target energy is known exactly, the data are noiseless and fully informative, and the optimization problem is solved globally.\\
Mechanically structured material networks provide another alternative to direct constitutive approximation. Deep material networks represented heterogeneous media through hierarchical homogenization and rotation operations and extended this construction to three-dimensional, finite-strain, and history-dependent response~\cite{LiuWuKoishi2019DMN,LiuWu2019ThreeDimensionalDMN,GajekSchneiderBoehlke2020DMN}. Transfer learning, parametric morphology representations, and recursive initialization extended the architecture to material families and improved its calibration and interpretation~\cite{LiuWuKoishi2019DMNTransfer,Li2024ParametricDMN,ShinEtAl2023DMNQuilting}. Comparisons with interaction-based material networks confirmed that the embedded micromechanical mechanism affected offline and online performance~\cite{WanEtAl2024MaterialNetworks,WeiEtAl2026DMNReview}. These models do not belong to the fixed scalar-coordinate class investigated here and illustrate that mechanical structure is not intrinsically restrictive.\\
A major line of work enforced polyconvexity through convex neural potentials. Input-convex neural networks provided flexible parametrizations of convex functions~\cite{AmosXuKolter2017ICNN}. Klein et al.~\cite{KleinEtAl2022PolyconvexNN} applied such potentials either to the complete minor tuple or to prescribed objective, material-symmetric, and polyconvex scalar coordinates. The invariant-based construction enforced objectivity through its inputs, whereas the published direct-minor model retained the complete minor tuple and addressed frame indifference through rotational data augmentation. The two constructions therefore retained different constitutive information and imposed frame indifference by different mechanisms.\\
Other architectures retained prescribed invariant channels but modified the outer dependence. Rectified univariate networks, monotone neural ODEs, and neural additive models generated convex nondecreasing contributions and positive mixtures, in some cases followed by symbolic regression~\cite{ChenGuilleminot2022Rectification,TacSahliCostabalTepole2022NODE,BahmaniSun2024PNAM}. Related PANNs incorporated normalization and growth conditions, parametric material dependence, thermoelastic coupling, or finite-strain viscoelastic evolution~\cite{LindenEtAl2023EnforcingPhysics,KleinEtAl2023ParametrizedPANN,FuhgEtAl2024Thermoelasticity}. The extension to learned free-energy and dissipation potentials demonstrated that the same principles also applied to incompressible viscoelasticity~\cite{KalinaBrummundKaestner2026Viscoelasticity}. These models enforced increasingly comprehensive constitutive requirements, but their structural guarantees did not determine the approximation properties of the selected state variables.\\
The internal representations also diversified. Input-convex Kolmogorov--Arnold networks replaced multilayer perceptrons by trainable univariate spline functions~\cite{ThakolkaranEtAl2025ICKAN}, while principal-stretch PANNs processed the principal and cofactor stretches through separate convex symmetric functions~\cite{BuganzaTepoleEtAl2025PrincipalStretches}. Generalized structural tensors and trainable invariant families adapted the anisotropic representation itself~\cite{KalinaEtAl2025GeneralizedStructureTensors,MartonovaGorielyKuhl2026GeneralizedInvariants}. For finite material groups, PANN-C models applied a shared convex isotone function to group-transformed triclinic coordinate tuples and averaged the resulting branches~\cite{KleinEtAl2026AnisotropicAdvances}. The general construction treated finite groups, whereas the published numerical realization and the certificate below specialize to cubic material behavior.\\
Prescribed scalar coordinates have a much older foundation in invariant theory. Classical work constructed integrity bases for polynomial strain-energy functions and for systems consisting of strain tensors and material directions~\cite{SmithRivlin1958AnisotropicElasticity,SmithEtAl1963CrystalClasses}. Spencer~\cite{Spencer1971Invariants} placed these constructions within a general representation theory, and later analyses distinguished algebraic completeness, irreducibility, and minimality and identified relations among classical generators~\cite{Boehler1977IsotropicScalarFunctions,PennisiTrovato1987Irreducibility,Miller2004MinimalInvariantBases}.\\
Structural tensors encoded preferred directions and material symmetry and permitted isotropic extensions of anisotropic constitutive functions~\cite{ZhangRychlewski1990StructuralTensors,ZhengSpencer1993Anisotropies}. Corresponding representation results used isotropic functions of the strain and structural arguments~\cite{Xiao1996IsotropicExtension,XiaoBruhnsMeyers2006StructuralTensors}. Man and Goddard~\cite{ManGoddard2018StructuralTensors} showed that the selected structural tensors could possess a larger isotropy group than the intended material class. A coordinate system with this excess symmetry identifies states which a general energy for the prescribed material group may distinguish, and no outer constitutive function can recover the lost information.\\
Polyconvex anisotropic models combined invariant representations with individually polyconvex deformation measures. Classical constructions covered transverse isotropy, orthotropy, and crystallographically motivated discrete anisotropies~\cite{SchroederNeff2003TransverseIsotropy,ItskovAksel2004AnisotropicPolyconvexity,SchroederNeffEbbing2008AnisotropicPolyconvexity}. Recent work constructed minimal integrity bases for crystal and non-crystal anisotropies and generated polyconvex coordinate systems through group symmetrization~\cite{RiemerEtAl2026MinimalIntegrityBases,KleinEtAl2026AnisotropicAdvances}. Algebraic completeness, minimality, and functional representation do not, however, imply that every polyconvex energy admits a convex isotone factorization through the resulting finite system.\\
Such a factorization is substantially stronger than orbit separation. A convex isotone outer function preserves coordinate orders and Jensen inequalities inherited from the inner representation, although general polyconvex energies need not satisfy these additional relations. A complete or minimal invariant system may therefore fail to be expressive under the prescribed outer dependence.\\
Neither exact symmetry nor convex neural representation causes this obstruction by itself. Universal approximation was established for invariant and equivariant networks under compact and finite group actions, including Reynolds-type constructions~\cite{Yarotsky2022InvariantApproximation,SannaiTakaiCordonnier2019FiniteGroups,SannaiKawanoKumagai2024ReynoldsNetworks}. The relevant distinction lies in the information retained by the inner representation and whether this information supports the required convex factorization.\\
For isotropic hyperelasticity, reduced characterizations already separated general isotropic polyconvexity from convex isotone dependence on the classical quadratic invariants~\cite{Mielke2005IsotropicPolyconvexity}. Wiedemann and Peter~\cite{WiedemannPeter2026IsotropicPolyconvexity} characterized isotropic polyconvex functions through a joint representation of signed principal stretches and their elementary minors. Geuken et al.~\cite{GeukenEtAl2025IsotropicUAT} combined this representation with an input-convex potential and proved universal approximation for objective isotropic polyconvex energies. Convexity is therefore not the source of the learning gaps considered here.\\
Parameterized Procrustes invariants provide a second positive construction. Their atoms depend jointly on the deformation gradient and its cofactor and are objective, material-symmetric, and polyconvex~\cite{Schneider2026ProcrustesAtoms}. Finite subsets may be selected according to the target energy, compact deformation set, and approximation tolerance~\cite{Schneider2026UniversalInvariants}. This target-adaptive construction does not produce one universal finite list, but avoids committing to a fixed coordinate compression before the target and accuracy are known.\\
The available architectures and benchmarks make it possible to examine approximation properties independently of a particular training run. Ta{\c{c}} et al.~\cite{TacEtAl2024BenchmarkingHyperelasticity} found that CANN, ICNN, and NODE models reproduced the same experimental stresses with comparable accuracy while identifying different energies and tangent moduli. Invariant-based and direct-minor PANNs likewise showed architecture-dependent errors for selected deformation modes~\cite{KleinEtAl2022PolyconvexNN}. A recent preprint compared six approaches on the classical Treloar data and reported differences in complexity, computational cost, initialization sensitivity, and hyperparameter dependence despite accurate fits~\cite{HolthusenEtAl2026TreloarBenchmark}. Neural model selection also did not always identify the simplest expression within a fixed candidate family~\cite{HouEtAl2025BrainModelDiscovery}. Fit quality, identifiability, model complexity, and architectural expressivity are distinct criteria.\\
The present question also differs from possible limitations of polyconvexity itself, see Klein et al.~\cite{KleinEtAl2026LimitationsPolyconvexity}. Polyconvexity is a powerful sufficient condition for the variational treatment of finite-strain elasticity~\cite{Ball1976Polyconvexity}, while existence also holds for relevant material classes under different structural assumptions~\cite{Schneider2017BeyondPolyconvexity}. Every target energy considered here is objective, material-symmetric, and polyconvex. The negative results therefore identify additional restrictions of the architecture within the admissible target class.\\
This work develops finite certificates for these restrictions. Convex isotone outer functions preserve componentwise orders and barycentric inequalities of their inner coordinates. An admissible target which reverses one of these relations has a positive $C^0$ distance from the architecture on the corresponding finite state set. A related certificate applies when the coordinate channels are convex along a one-parameter deformation family while the target is strictly concave. Both mechanisms reduce an infinite-dimensional approximation question to explicitly verifiable inequalities, see Section~\ref{sec:explicitBarriers}.\\
For several architectures, finite-dimensional numerical searches guided the selection of deformation states and target parameters. The architecture-dependent searches favored either an order reversal or a positive Jensen gap. Every numerically discovered witness reported below was subsequently replaced by rational data and verified by exact arithmetic. This numerical-exact workflow may assist the analysis of further architectures, but it is not a general decision procedure.\\
The certificates establish concavity or order obstructions for classical polyconvex systems with isotropic and several anisotropic material symmetries and for additive, mixed-channel, invariant-based, principal-stretch, and cubically group-symmetrized neural architectures, see Section~\ref{sec:implications}. Because the bounds follow from defining relations of the complete model classes, additional data, wider networks, and improved optimization cannot remove them. The explicit targets are chosen for analytical transparency and may be nonsmooth, but smooth objective, material-symmetric, and polyconvex targets retain a positive approximation bound on the relevant compact control regions. For continuously differentiable targets, the obstruction also yields a positive lower bound for approximation of the first Piola--Kirchhoff stress.\\
The contributions of this work are threefold.
\begin{enumerate}[label=\textup{(\roman*)}]
\item We derive finite order, barycentric, and concavity certificates which turn structural relations imposed by invariant architectures into explicit positive $C^0$ approximation bounds.
\item We apply the certificates to classical polyconvex invariant systems and several published neural constitutive architectures. Numerically discovered witnesses were replaced by rational data and verified by exact arithmetic.
\item We show that the barriers persist for smooth admissible strain-energy functions and imply corresponding restrictions on approximation of the first Piola--Kirchhoff stress.
\end{enumerate}
The results concern the concrete systems and architecture classes examined below. They do not imply that convex neural constitutive models or finite invariant representations are intrinsically non-expressive. In particular, the joint signed-spectral architecture of Geuken et al.~\cite{GeukenEtAl2025IsotropicUAT} and the target-adaptive Procrustes construction~\cite{Schneider2026ProcrustesAtoms,Schneider2026UniversalInvariants} are not covered by the present barriers.


\section{Non-expressivity of classical invariant systems}
\label{sec:explicitBarriers}

\subsection{Constitutive setting and non-expressivity certificates} 
\label{sec:explicitBarriers_certificates}

Classical invariant-based hyperelastic models represent the constitutive response through finitely many scalar deformation measures and an outer constitutive function. This construction underlies established formulations of anisotropic polyconvexity~\cite{SchroederNeff2003TransverseIsotropy,SchroederNeffEbbing2008AnisotropicPolyconvexity} and recent physics-augmented neural material models~\cite{KleinEtAl2022PolyconvexNN,KleinEtAl2026AnisotropicAdvances,Schneider2026UniversalInvariants}. Let $\symmetrygroup \subseteq \SO$ be a closed material symmetry group and consider a fixed finite system of objective, $\symmetrygroup$-symmetric, and polyconvex constitutive coordinates
\begin{equation}\label{eq:explicitBarriers_invariant_system}
	\mathcal{I}_N := (I_1,\ldots,I_N) : \GLp \rightarrow \R^N.
\end{equation}
Throughout this work, a polyconvex energy is understood to admit a real-valued convex lift on the complete open minor domain~\cite{Ball1976Polyconvexity,Ciarlet1988Elasticity}
\begin{equation}\label{eq:explicitBarriers_minor_domain} 
	\mathcal{D} := \R^{3\times3}\times\R^{3\times3}\times\R_{>0}.
\end{equation}
The coordinates in eq.~\eqref{eq:explicitBarriers_invariant_system} determine which deformation states the constitutive model can distinguish. The associated hyperelastic energies have the form
\begin{equation}\label{eq:explicitBarriers_ci_architecture}
	W_{\Phi}(\fF) := \Phi\bigl(I_1(\fF),\ldots,I_N(\fF),\det\fF,-\det\fF\bigr),
\end{equation}
with a finite-valued, convex, and isotone outer constitutive function
\begin{equation}\label{eq:explicitBarriers_outer_function}
	\Phi : \R^{N+2} \rightarrow \R.
\end{equation}
Here, isotonicity means that the function is coordinatewise nondecreasing. Equivalently, isotonicity requires the implication
\begin{equation}\label{eq:explicitBarriers_outer_isotonicity}
	\fx \leq \fy \quad \Longrightarrow \quad \Phi(\fx) \leq \Phi(\fy) \quad \text{for all} \quad \fx,\fy \in \R^{N+2},
\end{equation}
where the vector inequality is understood componentwise.\\
Note that the determinant is supplied to the function in eq.~\eqref{eq:explicitBarriers_ci_architecture} in both signs because isotonicity would otherwise admit only non-negative determinant slopes. Every real coefficient $c$ may be split according to the rule
\begin{equation}\label{eq:explicitBarriers_determinant_slope_decomposition}
	c \, J = c_+ \, J + c_-(-J) \quad \text{with} \quad c_\pm := \max\{\pm c,0\}.
\end{equation}
Both coefficients in eq.~\eqref{eq:explicitBarriers_determinant_slope_decomposition} are non-negative. The two determinant coordinates in eq.~\eqref{eq:explicitBarriers_ci_architecture} therefore permit arbitrary affine volumetric contributions without abandoning isotonicity of the outer constitutive function in eq.~\eqref{eq:explicitBarriers_outer_function}.\\
For every index $i=1,\ldots,N$, polyconvexity of the coordinate $I_i$ provides a convex lift
\begin{equation}\label{eq:explicitBarriers_coordinate_lifts}
	\widehat I_i : \R^{3\times3}\times\R^{3\times3}\times\R_{>0}\rightarrow\R \quad \text{satisfying} \quad I_i(\fF)=\widehat I_i(\fF,\cof\fF,\det\fF).
\end{equation}
The corresponding lift of the energy in eq.~\eqref{eq:explicitBarriers_ci_architecture} reads
\begin{equation}\label{eq:explicitBarriers_energy_lift}
	\widehat W_{\Phi}(\fF,\fH,J) := \Phi\bigl(\widehat I_1(\fF,\fH,J),\ldots,\widehat I_N(\fF,\fH,J),J,-J\bigr).
\end{equation}
Every coordinate lift in eq.~\eqref{eq:explicitBarriers_coordinate_lifts} is convex, whereas the last two arguments in eq.~\eqref{eq:explicitBarriers_energy_lift} are affine. Convexity and isotonicity of the outer function therefore imply convexity of the energy lift $\widehat W_{\Phi}$ by the standard composition rule for convex functions~\cite[Section~3.2.4]{BoydVandenberghe2004ConvexOptimization}. Its physical pullback satisfies the identity
\begin{equation}\label{eq:explicitBarriers_energy_pullback}
	W_{\Phi}(\fF)=\widehat W_{\Phi}(\fF,\cof\fF,\det\fF),
\end{equation}
which establishes polyconvexity of the hyperelastic energy in eq.~\eqref{eq:explicitBarriers_ci_architecture}.\\
The composition principle above provides a sufficient construction of polyconvex hyperelastic energies. It does not imply that a prescribed finite coordinate system can represent or approximate every admissible material law. For a compact set $K \subseteq \GLp$ and a target energy $W : \GLp \rightarrow \R$, we define the approximation error
\begin{equation}\label{eq:explicitBarriers_compact_approximation_error}
	\mathcal{E}_{\mathcal{I}_N}(W;K) := \inf\left\{\sup_{\fF \in K}\left|W(\fF)-W_{\Phi}(\fF)\right| \,\middle|\, \Phi : \R^{N+2} \rightarrow \R \text{ is convex and isotone}\right\}.
\end{equation}
This work considers the target class
\begin{equation}\label{eq:explicitBarriers_target_class}
	\mathcal{W}_{\symmetrygroup}^{\mathrm{pc}} := \bigl\{W : \GLp \rightarrow \R \mid W \text{ is objective, $\symmetrygroup$-symmetric, and polyconvex}\bigr\}.
\end{equation}
A fixed system $\mathcal{I}_N$ of the form in eq.~\eqref{eq:explicitBarriers_invariant_system} is called expressive if the error in eq.~\eqref{eq:explicitBarriers_compact_approximation_error} vanishes for every target energy $W \in \mathcal{W}_{\symmetrygroup}^{\mathrm{pc}}$ and every compact set $K \subseteq \GLp$. In particular, a positive value of the error for a single target energy $W \in \mathcal{W}_{\symmetrygroup}^{\mathrm{pc}}$ and a single compact set $K \subseteq \GLp$ proves that the invariant system $\mathcal{I}_N$ is not expressive.\\
For notational convenience, we introduce the full coordinate map
\begin{equation}\label{eq:explicitBarriers_full_invariant_map}
	\mathcal{Z}_N : \GLp \rightarrow \R^{N+2}, \qquad \mathcal{Z}_N(\fF) := \bigl(I_1(\fF),\ldots,I_N(\fF),\det\fF,-\det\fF\bigr).
\end{equation}
The certificates for non-expressivity of a specific invariant system are based on the following elementary lower bound.
\begin{lem}[Barycentric error bound]
\label{lem:explicitBarriers_barycentric_error_bound}
	Suppose that three deformation states $\fF_1,\fF_2,\fF_3 \in \GLp$ and a number $\lambda \in [0,1]$ satisfy the componentwise barycentric inequality
	\begin{equation}\label{eq:explicitBarriers_jensen_coordinate_condition}
		\mathcal{Z}_N(\fF_1) \leq \lambda\,\mathcal{Z}_N(\fF_2)+(1-\lambda)\,\mathcal{Z}_N(\fF_3).
	\end{equation}
	Then, for every energy $W: \GLp \rightarrow \R $, the estimate
	\begin{equation}\label{eq:explicitBarriers_barycentric_error_bound}
		W(\fF_1)-\lambda\,W(\fF_2)-(1-\lambda)\,W(\fF_3) \leq 2\,\mathcal{E}_{\mathcal{I}_N}\bigl(W;\{\fF_1,\fF_2,\fF_3\}\bigr)
	\end{equation}
	holds.
\end{lem}
The arguments are elementary and are collected in Appendix~\ref{apx:explicitBarriers_barycentric_error_bound}. Lemma~\ref{lem:explicitBarriers_barycentric_error_bound} leads to two certificates for non-expressivity of the invariant system in eq.~\eqref{eq:explicitBarriers_invariant_system}.
\begin{enumerate}[label=\textup{(\roman*)}]
	\item For a fixed energy $W \in \mathcal{W}_{\symmetrygroup}^{\mathrm{pc}}$, suppose that three deformation states $\fF_1,\fF_2,\fF_3 \in \GLp$ and a number $\lambda \in (0,1)$ satisfy the componentwise barycentric inequality in eq.~\eqref{eq:explicitBarriers_jensen_coordinate_condition} and possess the positive Jensen gap
	\begin{equation}\label{eq:explicitBarriers_positive_jensen_gap}
		\Delta_W := W(\fF_1)-\lambda\,W(\fF_2)-(1-\lambda)\,W(\fF_3) > 0.
	\end{equation}
	Then, the lower bound
	\begin{equation}\label{eq:explicitBarriers_jensen_error_lower_bound}
		\mathcal{E}_{\mathcal{I}_N}\bigl(W;\{\fF_1,\fF_2,\fF_3\}\bigr) \geq \frac{\Delta_W}{2} > 0
	\end{equation}
	holds. In particular, the invariant system in eq.~\eqref{eq:explicitBarriers_invariant_system} is not expressive for the target class in eq.~\eqref{eq:explicitBarriers_target_class}.
	\item Suppose that two deformation gradients $\fF_1,\fF_2 \in \GLp$ satisfy the componentwise order
	\begin{equation}\label{eq:explicitBarriers_coordinate_order}
		\mathcal{Z}_N(\fF_1) \leq \mathcal{Z}_N(\fF_2)
	\end{equation}
	and that an energy $W \in \mathcal{W}_{\symmetrygroup}^{\mathrm{pc}}$ reverses this order according to the strict inequality
	\begin{equation}\label{eq:explicitBarriers_reversed_energy_order}
		W(\fF_1) > W(\fF_2).
	\end{equation}
	Then, the estimate
	\begin{equation}\label{eq:explicitBarriers_order_error_lower_bound}
		\mathcal{E}_{\mathcal{I}_N}\bigl(W;\{\fF_1,\fF_2\}\bigr) \geq \frac{W(\fF_1)-W(\fF_2)}{2} > 0
	\end{equation}
	holds. In particular, the invariant system in eq.~\eqref{eq:explicitBarriers_invariant_system} is not expressive for the target class in eq.~\eqref{eq:explicitBarriers_target_class}.
\end{enumerate}
The first certificate is a direct consequence of Lemma~\ref{lem:explicitBarriers_barycentric_error_bound}. The second certificate follows from the first by setting $\fF_3 := \fF_2$.\\
We frequently apply the first certificate along one-parameter families of deformation gradients. The resulting criterion is summarized in the following corollary and follows directly from the first certificate.
\begin{cor}[Concave-curve certificate]
\label{cor:explicitBarriers_concave_curve}
	Let $\mathcal{R} \subseteq \R$ be an interval with non-empty interior and let
	\begin{equation}\label{eq:explicitBarriers_concave_curve}
		\fGamma : \mathcal{R} \rightarrow \GLp
	\end{equation}
	be a curve such that every component of the mapping
	\begin{equation}\label{eq:explicitBarriers_convex_invariant_curve}
		\mathcal{R} \ni r \mapsto \mathcal{Z}_N(\fGamma(r))
	\end{equation}
	to the coordinate space is convex. If, for an energy $W \in \mathcal{W}_{\symmetrygroup}^{\mathrm{pc}}$, the function
	\begin{equation}\label{eq:explicitBarriers_concave_target_curve}
		\mathcal{R} \ni r \mapsto W(\fGamma(r))
	\end{equation}
	is strictly concave, then the invariant system $\mathcal{I}_N$ is not expressive for the target class in eq.~\eqref{eq:explicitBarriers_target_class}.
\end{cor}
The validity of this statement is readily verified: Choose distinct points $r_1,r_2\in\mathcal{R}$ and a coefficient $\lambda\in(0,1)$, and set $r_0:=\lambda\,r_1+(1-\lambda)\,r_2$. Componentwise convexity of the coordinate curve and strict concavity of the target curve yield the barycentric inequality in eq.~\eqref{eq:explicitBarriers_jensen_coordinate_condition} and a positive Jensen gap, respectively. The assertion of Cor.~\ref{cor:explicitBarriers_concave_curve} then follows from Lemma~\ref{lem:explicitBarriers_barycentric_error_bound}.\\
In hyperelasticity, the first derivative of the stored energy determines the first Piola--Kirchhoff stress. It is therefore relevant whether the preceding energy barriers also persist for smooth target energies and exclude approximation of the associated stresses. Both conclusions hold independently of the particular finite-state certificate.
\begin{prop}[Smooth targets and stress approximation]
\label{prop:explicitBarriers_smooth_stress}
	Let $W \in \mathcal{W}_{\symmetrygroup}^{\mathrm{pc}}$, and suppose that the expressivity gap
	\begin{equation}\label{eq:explicitBarriers_positive_c0_error}
		\mathcal{E}_{\mathcal{I}_N}(W;K) > 0
	\end{equation}
	is positive on a nonempty compact set $K\subseteq\GLp$.
	\begin{enumerate}[label=\textup{(\roman*)}]
		\item There is a smooth energy $W_{\mathrm{sm}} \in \mathcal{W}_{\symmetrygroup}^{\mathrm{pc}}$ satisfying the condition
		\begin{equation}\label{eq:explicitBarriers_smooth_counterexample}
			\mathcal{E}_{\mathcal{I}_N}(W_{\mathrm{sm}};K)>0.
		\end{equation}
		\item If the target energy $W$ is continuously differentiable, there is a compact set $K^+\subseteq\GLp$ containing the original compact set $K$ such that the condition
		\begin{equation}\label{eq:explicitBarriers_stress_error_lower_bound}
			\inf\left\{ \max_{\fF \in K^+} \|D_{\fF}W(\fF) - D_{\fF}W_{\Phi}(\fF)\| \,\middle|\, \Phi : \R^{N+2}\rightarrow\R \text{ is convex and isotone},\ W_{\Phi}\in C^1(K^+)\right\} > 0
		\end{equation}
		holds. Here, the set $C^1(K^+)$ includes all functions that are continuously differentiable on an open neighborhood of the set $K^+$.
	\end{enumerate}
\end{prop}
The arguments are supplied in Appendix~\ref{apx:explicitBarriers_smooth_stress}. Proposition~\ref{prop:explicitBarriers_smooth_stress} shows that neither the possible non-smoothness of the explicit targets nor the restriction to stored-energy approximation causes the barriers derived below. Every counterexample may be replaced by a smooth one, and every continuously differentiable target with a positive $C^0$ approximation gap yields a positive lower bound for approximation of the first Piola--Kirchhoff stress.

\subsection{Classical isotropic invariants}
\label{sec:explicitBarriers_isotropic}

For isotropic hyperelasticity, the classical quadratic invariants of the deformation gradient and its cofactor are
\begin{equation}\label{eq:explicitBarriers_isotropic_invariants}
	I_{\fF}(\fF) := \|\fF\|^2, \qquad I_{\cof}(\fF) := \|\cof\fF\|^2.
\end{equation}
Together with the determinant, the functions in eq.~\eqref{eq:explicitBarriers_isotropic_invariants} form a classical invariant system for objective isotropic constitutive functions~\cite{TruesdellNoll2004FieldTheories,Ciarlet1988Elasticity}. They possess the convex lifts
\begin{equation}\label{eq:explicitBarriers_isotropic_invariant_lifts}
	\widehat I_{\fF}(\fF,\fH,J) := \|\fF\|^2, \qquad \widehat I_{\cof}(\fF,\fH,J) := \|\fH\|^2.
\end{equation}
The corresponding polyconvex constitutive architecture reads
\begin{equation}\label{eq:explicitBarriers_isotropic_architecture}
	W_{\Phi}(\fF) := \Phi\bigl(\|\fF\|^2,\|\cof\fF\|^2,\det\fF,-\det\fF\bigr),
\end{equation}
where $\Phi : \R^4 \rightarrow \R$ is convex and isotone. The architecture in eq.~\eqref{eq:explicitBarriers_isotropic_architecture} is a standard sufficient construction of isotropic polyconvex energies~\cite{Ball1976Polyconvexity,HartmannNeff2003PolynomialPolyconvexity}. Although the coordinates in eq.~\eqref{eq:explicitBarriers_isotropic_invariants} separate objective isotropic deformation states, the architecture is not expressive for the complete class of objective isotropic polyconvex energies.\\
Consider the largest principal stretch
\begin{equation}\label{eq:explicitBarriers_isotropic_target}
	W_{\max}(\fF) := \sigma_{\max}(\fF).
\end{equation}
The energy in eq.~\eqref{eq:explicitBarriers_isotropic_target} is objective, isotropic, and polyconvex. Indeed, it possesses the convex representation
\begin{equation}\label{eq:explicitBarriers_isotropic_target_representation}
	W_{\max}(\fF) = \max_{\fu \in S^2}\|\fF\fu\|
\end{equation}
with the unit sphere $S^2$ in three-space. For every fixed vector $\fu \in S^2$, the function $\GLp \ni \fF \mapsto \|\fF\fu\|$ is convex. As the supremum of an arbitrary family of convex functions is convex, the function \eqref{eq:explicitBarriers_isotropic_target_representation} is convex.
\\
To compare the target energy with the architecture in eq.~\eqref{eq:explicitBarriers_isotropic_architecture}, consider the isochoric deformation gradients
\begin{equation}\label{eq:explicitBarriers_isotropic_deformation_family}
	\fF_t := \operatorname{diag}(t,t^{-1},1), \qquad t \in [1,\infty).
\end{equation}
The two quadratic invariants coincide on this family. More precisely, the identities
\begin{equation}\label{eq:explicitBarriers_isotropic_coordinate_family}
	I_{\fF}(\fF_t) = I_{\cof}(\fF_t) = \zeta(t), \qquad \zeta(t) := t^2+t^{-2}+1
\end{equation}
hold for $t \geq 1$, whereas
\begin{equation}\label{eq:explicitBarriers_isotropic_determinant_family}
	\det\fF_t=1.
\end{equation}
For the invariant system
\begin{equation}\label{eq:explicitBarriers_isotropic_system}
	\mathcal{I}_{\mathrm{iso}} := \bigl(I_{\fF},I_{\cof}\bigr),
\end{equation}
the full coordinate map in eq.~\eqref{eq:explicitBarriers_full_invariant_map} therefore satisfies
\begin{equation}\label{eq:explicitBarriers_isotropic_full_invariant_family}
	\mathcal{Z}_2(\fF_t) = \bigl(\zeta(t),\zeta(t),1,-1\bigr).
\end{equation}
The target energy in eq.~\eqref{eq:explicitBarriers_isotropic_target} reduces to
\begin{equation}\label{eq:explicitBarriers_isotropic_target_family}
	W_{\max}(\fF_t) = \max\{t,t^{-1},1\}=t.
\end{equation}
Thus, the restriction of the target energy to the family in eq.~\eqref{eq:explicitBarriers_isotropic_deformation_family} is affine in $t$. This observation alone does not contradict the rank-one convexity of the architecture. The relevant parameter is the common invariant value $\zeta(t)$.\\
The function $\zeta$ in eq.~\eqref{eq:explicitBarriers_isotropic_coordinate_family} is strictly increasing and strictly convex on $(1,\infty)$:
\begin{equation}\label{eq:explicitBarriers_isotropic_coordinate_derivatives}
	\zeta'(t)=2t-2t^{-3}>0, \qquad \zeta''(t)=2+6\,t^{-4}>0.
\end{equation}
Consequently, the inverse function
\begin{equation}\label{eq:explicitBarriers_isotropic_inverse_coordinate}
	\eta := \zeta^{-1} : (3,\infty) \rightarrow (1,\infty)
\end{equation}
is strictly concave. Indeed, inverse differentiation and eq.~\eqref{eq:explicitBarriers_isotropic_coordinate_derivatives} yield the identity
\begin{equation}\label{eq:explicitBarriers_isotropic_inverse_concavity}
	\eta''(\zeta(t)) = -\frac{\zeta''(t)}{(\zeta'(t))^3}<0 \quad \text{for} \quad t>1.
\end{equation}
Reparametrize the deformation family by its common invariant value according to the rule
\begin{equation}\label{eq:explicitBarriers_isotropic_reparametrized_curve}
	\fGamma : (3,\infty) \rightarrow \GLp, \qquad s \mapsto \fGamma(s) := \fF_{\eta(s)}.
\end{equation}
Equations~\eqref{eq:explicitBarriers_isotropic_full_invariant_family} and \eqref{eq:explicitBarriers_isotropic_inverse_coordinate} imply the affine representation
\begin{equation}\label{eq:explicitBarriers_isotropic_affine_invariant_curve}
	\mathcal{Z}_2(\fGamma(s)) = (s,s,1,-1), \qquad s>3,
\end{equation}
whereas the target energy satisfies
\begin{equation}\label{eq:explicitBarriers_isotropic_concave_target_curve}
	W_{\max}(\fGamma(s)) = \eta(s), \qquad s>3.
\end{equation}
Hence, every component of the full invariant curve in eq.~\eqref{eq:explicitBarriers_isotropic_affine_invariant_curve} is affine, whereas the target curve in eq.~\eqref{eq:explicitBarriers_isotropic_concave_target_curve} is strictly concave. Therefore, Corollary~\ref{cor:explicitBarriers_concave_curve} implies:
\begin{prop}[Non-expressivity of the classical isotropic system]
\label{prop:explicitBarriers_isotropic_nonexpressivity}
	The invariant system $\mathcal{I}_{\mathrm{iso}}$ in eq.~\eqref{eq:explicitBarriers_isotropic_system} is not expressive for the class of objective isotropic polyconvex hyperelastic energies.
\end{prop}

\subsection{Classical transversely isotropic invariants}
\label{sec:explicitBarriers_transverseIsotropy}

Let $\fn \in S^2$ denote the preferred material axis. The proper transversely isotropic material group
\begin{equation}\label{eq:explicitBarriers_transverse_material_group}
	 \mathrm{D}_{\infty,\fn} := \bigl\{\fR \in \SO \mid \fR\fn \in \{\fn,-\fn\}\bigr\}. 
\end{equation} 
contains the connected subgroup $\mathrm{SO}(2)_{\fn}$ of rotations about the oriented axis $\fn$ and additional rotations which reverse its orientation.\\
Classical polyconvex systems for transverse isotropy supplement the isotropic coordinates in eq.~\eqref{eq:explicitBarriers_isotropic_invariants} by the axial line and area measures
\begin{equation}\label{eq:explicitBarriers_transverse_invariants}
	I_{\fn}^{\fF}(\fF) := \|\fF\fn\|^2, \qquad I_{\fn}^{\cof}(\fF) := \|\cof\fF\,\fn\|^2.
\end{equation}
The functions in eq.~\eqref{eq:explicitBarriers_transverse_invariants} are objective, polyconvex, and invariant under the transversely isotropic material group~\cite{SchroederNeff2003TransverseIsotropy,ItskovAksel2004AnisotropicPolyconvexity,BalzaniEtAl2006SoftTissues} associated with the axis $\fn$. They possess the convex lifts
\begin{equation}\label{eq:explicitBarriers_transverse_invariant_lifts}
	\widehat I_{\fn}^{\fF}(\fF,\fH,J) := \|\fF\fn\|^2, \qquad \widehat I_{\fn}^{\cof}(\fF,\fH,J) := \|\fH\fn\|^2.
\end{equation}
Consider the classical transversely isotropic system
\begin{equation}\label{eq:explicitBarriers_transverse_system}
	\mathcal{I}_{\mathrm{ti}} := \bigl(I_{\fF},I_{\cof},I_{\fn}^{\fF},I_{\fn}^{\cof}\bigr).
\end{equation}
Its convex-isotone constitutive architecture consists of the energies
\begin{equation}\label{eq:explicitBarriers_transverse_architecture}
	W_{\Phi}(\fF) := \Phi\bigl(I_{\fF}(\fF),I_{\cof}(\fF),I_{\fn}^{\fF}(\fF),I_{\fn}^{\cof}(\fF),\det\fF,-\det\fF\bigr),
\end{equation}
where $\Phi : \R^6 \rightarrow \R$ is convex and isotone.\\
Set $\fn := \fe_3$ and consider the reparametrized isochoric curve $\fGamma$ from eq.~\eqref{eq:explicitBarriers_isotropic_reparametrized_curve}. The axial line and area measures remain constant:
\begin{equation}\label{eq:explicitBarriers_transverse_invariant_curve}
	I_{\fn}^{\fF}(\fGamma(s))=I_{\fn}^{\cof}(\fGamma(s))=1, \qquad s>3.
\end{equation}
Together with eq.~\eqref{eq:explicitBarriers_isotropic_affine_invariant_curve}, the identity in eq.~\eqref{eq:explicitBarriers_transverse_invariant_curve} leads to the affine full invariant curve
\begin{equation}\label{eq:explicitBarriers_transverse_full_invariant_curve}
	\mathcal{Z}_4(\fGamma(s))=(s,s,1,1,1,-1), \qquad s>3.
\end{equation}
Consider the largest line stretch in the transverse material plane
\begin{equation}\label{eq:explicitBarriers_transverse_target}
	W_{\perp}(\fF) := \max_{\substack{\fu \in \fn^\perp\\\|\fu\|=1}}\|\fF\fu\|.
\end{equation}
The energy in eq.~\eqref{eq:explicitBarriers_transverse_target} is objective, polyconvex, and transversely isotropic. Its maximum representation identifies it as a rank-one-parameterized transversely isotropic Procrustes invariant~\cite{Schneider2026UniversalInvariants}. Along the curve $\fGamma$, the target satisfies
\begin{equation}\label{eq:explicitBarriers_transverse_target_curve}
	W_{\perp}(\fGamma(s))=\eta(s), \qquad s>3.
\end{equation}
The full invariant curve in eq.~\eqref{eq:explicitBarriers_transverse_full_invariant_curve} is affine, whereas the target curve in eq.~\eqref{eq:explicitBarriers_transverse_target_curve} is strictly concave. Therefore, Corollary~\ref{cor:explicitBarriers_concave_curve} applied to eqs.~\eqref{eq:explicitBarriers_transverse_full_invariant_curve} and \eqref{eq:explicitBarriers_transverse_target_curve} implies:
\begin{prop}[Non-expressivity of the classical transversely isotropic system]
\label{prop:explicitBarriers_transverse_nonexpressivity}
	The invariant system $\mathcal{I}_{\mathrm{ti}}$ in eq.~\eqref{eq:explicitBarriers_transverse_system} is not expressive for the class of objective, polyconvex, and $\mathrm{D}_{\infty,\fn}$-symmetric hyperelastic energies.
\end{prop}

\subsection{Classical invariants for discrete material symmetry} 
\label{sec:explicitBarriers_discreteSymmetry}

\subsubsection{Orthotropic symmetry}
\label{sec:explicitBarriers_rhombic}

For orthotropic (rhombic) symmetry, described by the four-element group
\begin{equation}\label{eq:explicitBarriers_rhombic_material_group} 
	\mathrm{D}_2 := \bigl\{\fI,\fR_1,\fR_2,\fR_3\bigr\}
\end{equation}
with
\begin{equation}\label{eq:explicitBarriers_orthotropic_material_group2} 
	\fR_1 := \operatorname{diag}(1,-1,-1), \quad \fR_2 := \operatorname{diag}(-1,1,-1), \quad \fR_3 := \operatorname{diag}(-1,-1,1),
\end{equation}
the published polyconvex invariant system supplements the isotropic coordinates in eq.~\eqref{eq:explicitBarriers_isotropic_invariants} by the diagonal projections of the right Cauchy--Green tensor and its cofactor with respect to three mutually orthogonal material directions~\cite{SchroederNeffEbbing2008AnisotropicPolyconvexity,KleinEtAl2022PolyconvexNN,KleinEtAl2026AnisotropicAdvances}. Let $\fe_1,\fe_2,\fe_3$ denote the canonical basis of $\R^3$ and define
\begin{equation}\label{eq:explicitBarriers_orthotropic_directional_invariants}
	I_i^{\fC}(\fF) := \fC : (\fe_i\otimes\fe_i), \qquad I_i^{\fG}(\fF) := \fG : (\fe_i\otimes\fe_i), \qquad i=1,2,3,
\end{equation}
with the right Cauchy--Green tensor and its cofactor
\begin{equation}\label{eq:explicitBarriers_orthotropic_cauchy_green_tensors}
	\fC := \fF^T\fF, \qquad \fG := (\cof\fF)^T\cof\fF.
\end{equation}
The directional invariants in eq.~\eqref{eq:explicitBarriers_orthotropic_directional_invariants} possess the representations
\begin{equation}\label{eq:explicitBarriers_orthotropic_directional_norms}
	I_i^{\fC}(\fF)=\|\fF\fe_i\|^2, \qquad I_i^{\fG}(\fF)=\|\cof\fF\,\fe_i\|^2,
\end{equation}
and therefore admit convex lifts in the independent minor variables. The invariant system considered below is
\begin{equation}\label{eq:explicitBarriers_orthotropic_system}
	\mathcal{I}_{\mathrm{rh}} := \bigl(I_{\fF},I_{\cof},I_1^{\fC},I_2^{\fC},I_3^{\fC},I_1^{\fG},I_2^{\fG},I_3^{\fG}\bigr).
\end{equation}
The coordinates in eq.~\eqref{eq:explicitBarriers_orthotropic_system}, together with the determinant coordinates, are objective, polyconvex, and invariant under the orthotropic material group $\mathrm{D}_2$~\cite{SchroederNeffEbbing2008AnisotropicPolyconvexity,KleinEtAl2022PolyconvexNN,KleinEtAl2026AnisotropicAdvances}.\\
Consider the simple-shear curve
\begin{equation}\label{eq:explicitBarriers_orthotropic_deformation_curve}
	\fGamma_{\mathrm{rh}} : [0,\infty) \rightarrow \GLp, \qquad r \mapsto \fGamma_{\mathrm{rh}}(r) := \fI+\sqrt{r}\,\fe_1\otimes\fe_2.
\end{equation}
The deformation gradients in eq.~\eqref{eq:explicitBarriers_orthotropic_deformation_curve} are isochoric and satisfy
\begin{equation}\label{eq:explicitBarriers_orthotropic_cofactor_curve}
	\cof\fGamma_{\mathrm{rh}}(r)=\fI-\sqrt{r}\,\fe_2\otimes\fe_1, \qquad \det\fGamma_{\mathrm{rh}}(r)=1.
\end{equation}
The isotropic invariants reduce to
\begin{equation}\label{eq:explicitBarriers_orthotropic_isotropic_curve}
	I_{\fF}(\fGamma_{\mathrm{rh}}(r))=I_{\cof}(\fGamma_{\mathrm{rh}}(r))=3+r.
\end{equation}
The directional projections of the right Cauchy--Green tensor satisfy
\begin{equation}\label{eq:explicitBarriers_orthotropic_cauchy_green_curve}
	\bigl(I_1^{\fC},I_2^{\fC},I_3^{\fC}\bigr)(\fGamma_{\mathrm{rh}}(r))=(1,1+r,1),
\end{equation}
whereas the cofactor projections satisfy
\begin{equation}\label{eq:explicitBarriers_orthotropic_cofactor_cauchy_green_curve}
	\bigl(I_1^{\fG},I_2^{\fG},I_3^{\fG}\bigr)(\fGamma_{\mathrm{rh}}(r))=(1+r,1,1).
\end{equation}
Equations~\eqref{eq:explicitBarriers_orthotropic_isotropic_curve}--\eqref{eq:explicitBarriers_orthotropic_cofactor_cauchy_green_curve} show that every component of the full invariant curve associated with the system in eq.~\eqref{eq:explicitBarriers_orthotropic_system} is affine in $r$.\\
Consider the material line stretch
\begin{equation}\label{eq:explicitBarriers_orthotropic_target}
	W_{\mathrm{rh}}(\fF) := \max_{\fR\in\mathrm{D}_2}\|\fF\fR\fe_2\|=\|\fF\fe_2\|.
\end{equation}
The energy in eq.~\eqref{eq:explicitBarriers_orthotropic_target} is objective, polyconvex, and $\mathrm{D}_2$-symmetric. Its maximum representation identifies it as a rank-one-parameterized $\mathrm{D}_2$-adapted Procrustes invariant~\cite{Schneider2026UniversalInvariants}. Along the curve in eq.~\eqref{eq:explicitBarriers_orthotropic_deformation_curve}, the target satisfies
\begin{equation}\label{eq:explicitBarriers_orthotropic_target_curve}
	W_{\mathrm{rh}}(\fGamma_{\mathrm{rh}}(r))=\sqrt{1+r}.
\end{equation}
The full invariant curve is affine in $r$, whereas the target curve in eq.~\eqref{eq:explicitBarriers_orthotropic_target_curve} is strictly concave.
\begin{prop}[Non-expressivity of the classical orthotropic system]
\label{prop:explicitBarriers_orthotropic_nonexpressivity}
	The invariant system $\mathcal{I}_{\mathrm{rh}}$ in eq.~\eqref{eq:explicitBarriers_orthotropic_system} is not expressive for the class of objective, polyconvex, and $\mathrm{D}_2$-symmetric hyperelastic energies.
\end{prop}
Corollary~\ref{cor:explicitBarriers_concave_curve} applied to eqs.~\eqref{eq:explicitBarriers_orthotropic_deformation_curve} and \eqref{eq:explicitBarriers_orthotropic_target_curve} proves the assertion.

\subsubsection{Monoclinic symmetry}
\label{sec:explicitBarriers_monoclinic}

Let $\fe_1,\fe_2,\fe_3$ denote the canonical basis of $\R^3$. The proper monoclinic material group is
\begin{equation}\label{eq:explicitBarriers_monoclinic_material_group}
	\mathrm{C}_2 := \bigl\{\fI,\fR_{\pi}\bigr\} \quad \text{with} \quad \fR_{\pi} := \operatorname{diag}(-1,-1,1).
\end{equation}
The nontrivial group element in eq.~\eqref{eq:explicitBarriers_monoclinic_material_group} is the rotation through the angle $\pi$ about the material axis $\fe_3$. The published polyconvex invariant system for this symmetry group uses the positive semidefinite structural tensors
\begin{equation}\label{eq:explicitBarriers_monoclinic_structural_tensors}
	\fM_1 := \fe_1\otimes\fe_1, \qquad \fM_2 := (\fe_1+\fe_2)\otimes(\fe_1+\fe_2)+2\,\fe_1\otimes\fe_1+\fe_2\otimes\fe_2
\end{equation}
and supplements the isotropic coordinates in eq.~\eqref{eq:explicitBarriers_isotropic_invariants} by the five invariants~\cite{SchroederNeffEbbing2008AnisotropicPolyconvexity,KleinEtAl2026AnisotropicAdvances}
\begin{equation}\label{eq:explicitBarriers_monoclinic_invariants}
	\begin{aligned}
		I_1^{\mathrm{mon}}(\fF) &:= \fC : \fM_1, \qquad I_2^{\mathrm{mon}}(\fF) := \fC : \fM_2, \qquad I_3^{\mathrm{mon}}(\fF) := \fC : \fM_2^2,\\
		I_4^{\mathrm{mon}}(\fF) &:= \fG : \fM_1, \qquad I_5^{\mathrm{mon}}(\fF) := \fG : \fM_2,
	\end{aligned}
\end{equation}
where the right Cauchy--Green tensors $\fC$ and $\fG$ are defined in eq.~\eqref{eq:explicitBarriers_orthotropic_cauchy_green_tensors}. The positive semidefiniteness of the structural tensors in eq.~\eqref{eq:explicitBarriers_monoclinic_structural_tensors} establishes polyconvexity of the functions in eq.~\eqref{eq:explicitBarriers_monoclinic_invariants}. The classical monoclinic system considered below is
\begin{equation}\label{eq:explicitBarriers_monoclinic_system}
	\mathcal{I}_{\mathrm{mon}} := \bigl(I_{\fF},I_{\cof},I_1^{\mathrm{mon}},I_2^{\mathrm{mon}},I_3^{\mathrm{mon}},I_4^{\mathrm{mon}},I_5^{\mathrm{mon}}\bigr).
\end{equation}
Consider the isochoric shear curve
\begin{equation}\label{eq:explicitBarriers_monoclinic_deformation_curve}
	\fGamma_{\mathrm{mon}} : [0,\infty) \rightarrow \GLp, \qquad r \mapsto \fGamma_{\mathrm{mon}}(r) := \fI+\sqrt{r}\,\fe_3\otimes\fe_1.
\end{equation}
The deformation gradient, its cofactor, and its determinant satisfy
\begin{equation}\label{eq:explicitBarriers_monoclinic_minor_curve}
	\fGamma_{\mathrm{mon}}(r)=\fI+\sqrt{r}\,\fe_3\otimes\fe_1, \qquad \cof\fGamma_{\mathrm{mon}}(r)=\fI-\sqrt{r}\,\fe_1\otimes\fe_3, \qquad \det\fGamma_{\mathrm{mon}}(r)=1.
\end{equation}
The isotropic coordinates reduce to the expression
\begin{equation}\label{eq:explicitBarriers_monoclinic_isotropic_curve}
	I_{\fF}(\fGamma_{\mathrm{mon}}(r))=I_{\cof}(\fGamma_{\mathrm{mon}}(r))=3+r.
\end{equation}
Direct evaluation of the five monoclinic coordinates in eq.~\eqref{eq:explicitBarriers_monoclinic_invariants} yields the formula
\begin{equation}\label{eq:explicitBarriers_monoclinic_invariant_curve}
	\bigl(I_1^{\mathrm{mon}},I_2^{\mathrm{mon}},I_3^{\mathrm{mon}},I_4^{\mathrm{mon}},I_5^{\mathrm{mon}}\bigr)(\fGamma_{\mathrm{mon}}(r))=(1+r,5+3r,15+10r,1,5).
\end{equation}
Equations~\eqref{eq:explicitBarriers_monoclinic_minor_curve}--\eqref{eq:explicitBarriers_monoclinic_invariant_curve} show that every component of the full invariant curve associated with the system in eq.~\eqref{eq:explicitBarriers_monoclinic_system} is affine in $r$.\\
Consider the material line stretch
\begin{equation}\label{eq:explicitBarriers_monoclinic_target}
	W_{\mathrm{mon}}(\fF) := \max_{\fR\in\mathrm{C}_2}\|\fF\fR\fe_1\|=\|\fF\fe_1\|.
\end{equation}
The energy in eq.~\eqref{eq:explicitBarriers_monoclinic_target} is objective, polyconvex, and $\mathrm{C}_2$-symmetric. Its maximum representation identifies it as a rank-one-parameterized $\mathrm{C}_2$-adapted Procrustes invariant~\cite{Schneider2026UniversalInvariants}. Along the curve in eq.~\eqref{eq:explicitBarriers_monoclinic_deformation_curve}, the target satisfies
\begin{equation}\label{eq:explicitBarriers_monoclinic_target_curve}
	W_{\mathrm{mon}}(\fGamma_{\mathrm{mon}}(r))=\sqrt{1+r}.
\end{equation}
The full invariant curve is affine in $r$, whereas the target curve in eq.~\eqref{eq:explicitBarriers_monoclinic_target_curve} is strictly concave.

\begin{prop}[Non-expressivity of the classical monoclinic system]
\label{prop:explicitBarriers_monoclinic_nonexpressivity}
	The invariant system $\mathcal{I}_{\mathrm{mon}}$ in eq.~\eqref{eq:explicitBarriers_monoclinic_system} is not expressive for the class of objective, polyconvex, and $\mathrm{C}_2$-symmetric hyperelastic energies.
\end{prop}
Equations~\eqref{eq:explicitBarriers_monoclinic_minor_curve}--\eqref{eq:explicitBarriers_monoclinic_invariant_curve} and the strictly concave target curve in eq.~\eqref{eq:explicitBarriers_monoclinic_target_curve} satisfy the assumptions of Corollary~\ref{cor:explicitBarriers_concave_curve}. The asserted non-expressivity follows.

\subsubsection{Tetragonal symmetry}
\label{sec:explicitBarriers_tetragonal}

Let $\fe_1,\fe_2,\fe_3$ denote the canonical basis of $\R^3$. The proper tetragonal material group is
\begin{equation}\label{eq:explicitBarriers_tetragonal_material_group}
	\mathrm{D}_4 := \bigl\{\fR_3^k,\fR_1\fR_3^k \mid k=0,1,2,3\bigr\} \quad \text{with} \quad \fR_3 := \begin{pmatrix}0&-1&0\\1&0&0\\0&0&1\end{pmatrix}, \qquad \fR_1 := \operatorname{diag}(1,-1,-1).
\end{equation}
The generators $\fR_3$ and $\fR_1$ describe rotations through the angles $\pi/2$ about the material axis $\fe_3$ and $\pi$ about the material axis $\fe_1$, respectively. The published polyconvex invariant system for the group $\mathrm{D}_4$ uses the two orthogonal material directions
\begin{equation}\label{eq:explicitBarriers_tetragonal_material_directions}
	\fn^{(1)} := \fe_1, \qquad \fn^{(2)} := \fe_2
\end{equation}
and supplements the isotropic coordinates by the five invariants~\cite{KleinEtAl2026AnisotropicAdvances}
\begin{equation}\label{eq:explicitBarriers_tetragonal_invariants}
	\begin{aligned}
		I_1^{\mathrm{tet}}(\fF) &:= \sum_{i=1}^{2}\fC:\bigl(\fn^{(i)}\otimes\fn^{(i)}\bigr), &
		I_2^{\mathrm{tet}}(\fF) &:= \sum_{i=1}^{2}\left[\fC:\bigl(\fn^{(i)}\otimes\fn^{(i)}\bigr)\right]^2,\\
		I_3^{\mathrm{tet}}(\fF) &:= \sum_{i=1}^{2}\fG:\bigl(\fn^{(i)}\otimes\fn^{(i)}\bigr), &
		I_4^{\mathrm{tet}}(\fF) &:= \sum_{i=1}^{2}\left[\fG:\bigl(\fn^{(i)}\otimes\fn^{(i)}\bigr)\right]^2,\\
		I_5^{\mathrm{tet}}(\fF) &:= \sum_{i=1}^{2}\left[\fC:\bigl(\fn^{(i)}\otimes\fn^{(i)}\bigr)+\fG:\bigl(\fn^{(i)}\otimes\fn^{(i)}\bigr)\right]^2. &&
	\end{aligned}
\end{equation}
The functions in eq.~\eqref{eq:explicitBarriers_tetragonal_invariants}, together with the isotropic invariants and the determinant, form a polyconvex invariant system for the tetragonal group $\mathrm{D}_4$~\cite{KleinEtAl2026AnisotropicAdvances}. The corresponding invariant system reads
\begin{equation}\label{eq:explicitBarriers_tetragonal_system}
	\mathcal{I}_{\mathrm{tet}} := \bigl(I_{\fF},I_{\cof},I_1^{\mathrm{tet}},I_2^{\mathrm{tet}},I_3^{\mathrm{tet}},I_4^{\mathrm{tet}},I_5^{\mathrm{tet}}\bigr).
\end{equation}
Consider the isochoric shear curve
\begin{equation}\label{eq:explicitBarriers_tetragonal_deformation_curve}
	\fGamma_{\mathrm{tet}} : [0,\infty) \rightarrow \GLp, \qquad r \mapsto \fGamma_{\mathrm{tet}}(r) := \fI+\sqrt{r}\,\fe_3\otimes\fe_1.
\end{equation}
The deformation gradient, its cofactor, and its determinant satisfy
\begin{equation}\label{eq:explicitBarriers_tetragonal_minor_curve}
	\fGamma_{\mathrm{tet}}(r)=\fI+\sqrt{r}\,\fe_3\otimes\fe_1, \qquad \cof\fGamma_{\mathrm{tet}}(r)=\fI-\sqrt{r}\,\fe_1\otimes\fe_3, \qquad \det\fGamma_{\mathrm{tet}}(r)=1.
\end{equation}
The isotropic coordinates reduce to
\begin{equation}\label{eq:explicitBarriers_tetragonal_isotropic_curve}
	I_{\fF}(\fGamma_{\mathrm{tet}}(r))=I_{\cof}(\fGamma_{\mathrm{tet}}(r))=3+r.
\end{equation}
Direct evaluation of the tetragonal coordinates in eq.~\eqref{eq:explicitBarriers_tetragonal_invariants} yields
\begin{equation}\label{eq:explicitBarriers_tetragonal_invariant_curve}
	\begin{aligned}
		I_1^{\mathrm{tet}}(\fGamma_{\mathrm{tet}}(r)) &= 2+r, &
		I_2^{\mathrm{tet}}(\fGamma_{\mathrm{tet}}(r)) &= (1+r)^2+1,\\
		I_3^{\mathrm{tet}}(\fGamma_{\mathrm{tet}}(r)) &= 2, &
		I_4^{\mathrm{tet}}(\fGamma_{\mathrm{tet}}(r)) &= 2,\\
		I_5^{\mathrm{tet}}(\fGamma_{\mathrm{tet}}(r)) &= (2+r)^2+4. &&
	\end{aligned}
\end{equation}
Every component of the full invariant curve associated with the system in eq.~\eqref{eq:explicitBarriers_tetragonal_system} is therefore convex and nondecreasing in $r$.\\
Consider the maximal line stretch along the tetragonal material directions
\begin{equation}\label{eq:explicitBarriers_tetragonal_target}
	W_{\mathrm{tet}}(\fF) := \max_{\fR\in\mathrm{D}_4}\|\fF\fR\fe_1\|=\max\bigl\{\|\fF\fe_1\|,\|\fF\fe_2\|\bigr\}.
\end{equation}
The energy in eq.~\eqref{eq:explicitBarriers_tetragonal_target} is objective, polyconvex, and $\mathrm{D}_4$-symmetric. Its maximum representation identifies it as a rank-one-parameterized $\mathrm{D}_4$-adapted Procrustes invariant~\cite{Schneider2026UniversalInvariants}. Along the curve in eq.~\eqref{eq:explicitBarriers_tetragonal_deformation_curve}, the target satisfies
\begin{equation}\label{eq:explicitBarriers_tetragonal_target_curve}
	W_{\mathrm{tet}}(\fGamma_{\mathrm{tet}}(r))=\sqrt{1+r}.
\end{equation}
The full invariant curve is componentwise convex in $r$, whereas the target curve in eq.~\eqref{eq:explicitBarriers_tetragonal_target_curve} is strictly concave.
\begin{prop}[Non-expressivity of the tetragonal invariant system]
\label{prop:explicitBarriers_tetragonal_nonexpressivity}
	The invariant system $\mathcal{I}_{\mathrm{tet}}$ in eq.~\eqref{eq:explicitBarriers_tetragonal_system} is not expressive for the class of objective, polyconvex, and $\mathrm{D}_4$-symmetric hyperelastic energies.
\end{prop}
Equations~\eqref{eq:explicitBarriers_tetragonal_isotropic_curve} and \eqref{eq:explicitBarriers_tetragonal_invariant_curve} show that the full invariant curve is componentwise convex. Together with the strictly concave target curve in eq.~\eqref{eq:explicitBarriers_tetragonal_target_curve}, Corollary~\ref{cor:explicitBarriers_concave_curve} proves the assertion.

\subsubsection{Triclinic symmetry}
\label{sec:explicitBarriers_triclinic}

The proper triclinic material group is the trivial subgroup
\begin{equation}\label{eq:explicitBarriers_triclinic_material_group}
	\mathrm{C}_1 := \{\fI\} \subseteq \SO.
\end{equation}
The published coordinate-dependent polyconvex invariant system for the group $\mathrm{C}_1$ is constructed from the six material directions~\cite{SchroederNeffEbbing2008AnisotropicPolyconvexity,KleinEtAl2026AnisotropicAdvances}
\begin{equation}\label{eq:explicitBarriers_triclinic_material_directions}
	\fu_1 := \fe_1, \quad \fu_2 := \fe_2, \quad \fu_3 := \fe_3, \quad \fu_4 := \frac{\fe_1+\fe_2}{\sqrt{2}}, \quad \fu_5 := \frac{\fe_1+\fe_3}{\sqrt{2}}, \quad \fu_6 := \frac{\fe_2+\fe_3}{\sqrt{2}}.
\end{equation}
The corresponding projections of the right Cauchy--Green tensor and its cofactor are
\begin{equation}\label{eq:explicitBarriers_triclinic_invariants}
	I_i^{\fC}(\fF) := \fC : (\fu_i\otimes\fu_i) = \|\fF\fu_i\|^2, \qquad I_i^{\fG}(\fF) := \fG : (\fu_i\otimes\fu_i) = \|\cof\fF\,\fu_i\|^2, \qquad i=1,\ldots,6.
\end{equation}
The functions in eq.~\eqref{eq:explicitBarriers_triclinic_invariants} are objective and polyconvex. Together with the two determinant coordinates, they constitute the published fourteen-dimensional triclinic tuple~\cite{KleinEtAl2026AnisotropicAdvances}. Its twelve nonlinear coordinates form the invariant system
\begin{equation}\label{eq:explicitBarriers_triclinic_system}
	\mathcal{I}_{\mathrm{tri}} := \bigl(I_1^{\fC},\ldots,I_6^{\fC},I_1^{\fG},\ldots,I_6^{\fG}\bigr).
\end{equation}
The six projections $I_i^{\fC}$ determine the complete symmetric tensor $\fC$. Nevertheless, the system in eq.~\eqref{eq:explicitBarriers_triclinic_system} is not expressive through convex isotone outer functions.\\
Indeed, the rational tensors $\fC_1,\fC_2\in\operatorname{Sym}_+(3)$ constructed in Appendix~\ref{apx:explicitBarriers_triclinic_certificate} satisfy
\begin{equation}\label{eq:explicitBarriers_triclinic_determinants}
	\det\fC_1 = \det\fC_2
\end{equation}
and the strict projection orders
\begin{equation}\label{eq:explicitBarriers_triclinic_coordinate_order}
	\fu_i\cdot\fC_1\fu_i<\fu_i\cdot\fC_2\fu_i, \qquad \fu_i\cdot\cof\fC_1\fu_i<\fu_i\cdot\cof\fC_2\fu_i, \qquad i=1,\ldots,6.
\end{equation}
Define the corresponding deformation gradients by the positive definite square roots
\begin{equation}\label{eq:explicitBarriers_triclinic_deformation_states}
	\fF_1 := \fC_1^{1/2}, \qquad \fF_2 := \fC_2^{1/2}.
\end{equation}
The identities
\begin{equation}\label{eq:explicitBarriers_triclinic_induced_tensors}
	\fF_i^T\fF_i=\fC_i, \qquad (\cof\fF_i)^T\cof\fF_i=\cof\fC_i, \qquad i=1,2, \quad \text{and} \quad \det\fF_1=\det\fF_2,
\end{equation}
and the inequalities in eq.~\eqref{eq:explicitBarriers_triclinic_coordinate_order} imply the componentwise order
\begin{equation}\label{eq:explicitBarriers_triclinic_full_coordinate_order}
	\mathcal{Z}_{12}(\fF_1) \leq \mathcal{Z}_{12}(\fF_2).
\end{equation}
Consider the material direction
\begin{equation}\label{eq:explicitBarriers_triclinic_target_direction}
	\fu_{\ast} := \frac{\fe_1-\fe_2}{\sqrt{2}}
\end{equation}
and the corresponding line-stretch energy
\begin{equation}\label{eq:explicitBarriers_triclinic_target}
	W_{\mathrm{tri}}(\fF) := \|\fF\fu_{\ast}\|.
\end{equation}
The energy in eq.~\eqref{eq:explicitBarriers_triclinic_target} is objective, polyconvex, and $\mathrm{C}_1$-symmetric. It is a rank-one-parameterized triclinic Procrustes invariant~\cite{Schneider2026UniversalInvariants}. The exact calculation in Appendix~\ref{apx:explicitBarriers_triclinic_certificate} yields
\begin{equation}\label{eq:explicitBarriers_triclinic_target_difference}
	W_{\mathrm{tri}}(\fF_1)^2-W_{\mathrm{tri}}(\fF_2)^2
	=\fu_{\ast}\cdot(\fC_1-\fC_2)\fu_{\ast}
	=\frac{14791}{2500}>0.
\end{equation}
Consequently, the target possesses the reverse strict order
\begin{equation}\label{eq:explicitBarriers_triclinic_reversed_target_order}
	W_{\mathrm{tri}}(\fF_1)>W_{\mathrm{tri}}(\fF_2).
\end{equation}

\begin{prop}[Non-expressivity of the classical triclinic system]
\label{prop:explicitBarriers_triclinic_nonexpressivity}
	The invariant system $\mathcal{I}_{\mathrm{tri}}$ in eq.~\eqref{eq:explicitBarriers_triclinic_system} is not expressive for the class of objective triclinic polyconvex hyperelastic energies.
\end{prop}

The coordinate order in eq.~\eqref{eq:explicitBarriers_triclinic_full_coordinate_order} and the reverse target order in eq.~\eqref{eq:explicitBarriers_triclinic_reversed_target_order} satisfy the certificate in eq.~\eqref{eq:explicitBarriers_order_error_lower_bound}. Hence,
\begin{equation}\label{eq:explicitBarriers_triclinic_error_lower_bound}
	\mathcal{E}_{\mathcal{I}_{\mathrm{tri}}}\bigl(W_{\mathrm{tri}};\{\fF_1,\fF_2\}\bigr)
	\geq \frac{W_{\mathrm{tri}}(\fF_1)-W_{\mathrm{tri}}(\fF_2)}{2}>0,
\end{equation}
which proves Proposition~\ref{prop:explicitBarriers_triclinic_nonexpressivity}, as claimed.


\section{Investigation of neural constitutive architectures} 
\label{sec:implications}

\subsection{Additive and mixed-channel invariant models}
\label{sec:implications_additive}

The expressivity barriers in Section~\ref{sec:explicitBarriers} are independent of the neural parametrization of the outer constitutive functions. They apply directly to additive rectified models, neural additive models, and architectures with positive mixed-invariant channels whenever the prescribed coordinates induce convex energy curves for strictly concave polyconvex targets.\\
Chen and Guilleminot~\cite{ChenGuilleminot2022Rectification} construct polyconvex neural material models by rectifying unconstrained univariate neural networks. For isotropic hyperelasticity, the resulting strain-energy function has the additive form
\begin{equation}\label{eq:implications_rectified_isotropic_architecture}
	W_{\mathrm{rec}}(\fF) := \phi_1\bigl(I_{\fF}(\fF)\bigr) + \phi_2\bigl(I_{\cof}(\fF)\bigr) + \phi_3(\det\fF),
\end{equation}
where the functions $\phi_1$ and $\phi_2$ are convex and nondecreasing. The architecture in eq.~\eqref{eq:implications_rectified_isotropic_architecture} is an additive subclass of the classical isotropic architecture in eq.~\eqref{eq:explicitBarriers_isotropic_architecture}. Proposition~\ref{prop:explicitBarriers_isotropic_nonexpressivity} therefore applies directly.\\
For anisotropic hyperelasticity, Chen and Guilleminot~\cite{ChenGuilleminot2022Rectification} supplement the two isotropic channels by separately rectified functions of two quadratic fiber invariants. Let $\fa_1,\fa_2\in S^2$ denote two linearly independent material fiber directions and define
\begin{equation}\label{eq:implications_rectified_fiber_invariants}
	I_4^{(1)}(\fF) := \|\fF\fa_1\|^2, \qquad I_4^{(2)}(\fF) := \|\fF\fa_2\|^2.
\end{equation}
The corresponding architecture has the form
\begin{equation}\label{eq:implications_rectified_anisotropic_architecture}
	W_{\mathrm{rec}}^{\mathrm{aniso}}(\fF) := \phi_1\bigl(I_{\fF}(\fF)\bigr) + \phi_2\bigl(I_{\cof}(\fF)\bigr) + \phi_3\bigl(I_4^{(1)}(\fF)\bigr) + \phi_4\bigl(I_4^{(2)}(\fF)\bigr),
\end{equation}
up to the volumetric contribution and the affine normalization terms, where the functions $\phi_1,\ldots,\phi_4$ are convex and nondecreasing. Define the unit normal to the fiber plane by
\begin{equation}\label{eq:implications_rectified_anisotropic_normal}
	\fn := \frac{\fa_1\times\fa_2}{\|\fa_1\times\fa_2\|}.
\end{equation}
Consider the isochoric shear curve
\begin{equation}\label{eq:implications_rectified_anisotropic_curve}
	\fGamma_{\mathrm{fib}} : [0,\infty) \rightarrow \GLp, \qquad r \mapsto \fGamma_{\mathrm{fib}}(r) := \fI + \sqrt{r}\,\fn \otimes \fa_1.
\end{equation}
The invariant channels reduce to
\begin{equation}\label{eq:implications_rectified_anisotropic_coordinates}
	\begin{aligned}
		I_{\fF}(\fGamma_{\mathrm{fib}}(r)) &= I_{\cof}(\fGamma_{\mathrm{fib}}(r)) = 3 + r, \qquad I_4^{(1)}(\fGamma_{\mathrm{fib}}(r)) = 1 + r,\\
		I_4^{(2)}(\fGamma_{\mathrm{fib}}(r)) &= 1 + (\fa_1 \cdot \fa_2)^2 r.
	\end{aligned}
\end{equation}
Every channel in eq.~\eqref{eq:implications_rectified_anisotropic_coordinates} is affine and nondecreasing in $r$. The volumetric contribution is constant along the isochoric curve, whereas the normalization terms are affine in the channels. Hence, every energy in eq.~\eqref{eq:implications_rectified_anisotropic_architecture} is convex along the curve in eq.~\eqref{eq:implications_rectified_anisotropic_curve}.\\
Define the proper material symmetry group
\begin{equation}\label{eq:implications_rectified_anisotropic_material_group}
	\mathrm{C}_{2,\fn} := \{\fI,\fR_{\fn,\pi}\}, \qquad \fR_{\fn,\pi} := 2\,\fn\otimes\fn-\fI.
\end{equation}
The action of the nontrivial group element on the fiber directions satisfies
\begin{equation}\label{eq:implications_rectified_anisotropic_fiber_action}
	\fR_{\fn,\pi}\fa_1=-\fa_1, \qquad \fR_{\fn,\pi}\fa_2=-\fa_2.
\end{equation}
Every energy in eq.~\eqref{eq:implications_rectified_anisotropic_architecture} is therefore $\mathrm{C}_{2,\fn}$-symmetric. Consider the material line-stretch target
\begin{equation}\label{eq:implications_rectified_anisotropic_target}
	W_{\mathrm{fib}}(\fF) := \max_{\fR\in\mathrm{C}_{2,\fn}}\|\fF\fR\fa_1\|=\|\fF\fa_1\|.
\end{equation}
The energy in eq.~\eqref{eq:implications_rectified_anisotropic_target} is objective, $\mathrm{C}_{2,\fn}$-symmetric, and polyconvex. Along the curve in eq.~\eqref{eq:implications_rectified_anisotropic_curve}, the target satisfies
\begin{equation}\label{eq:implications_rectified_anisotropic_target_curve}
	W_{\mathrm{fib}}(\fGamma_{\mathrm{fib}}(r))=\sqrt{1+r}, \qquad r\geq0.
\end{equation}
The target curve in eq.~\eqref{eq:implications_rectified_anisotropic_target_curve} is strictly concave, whereas every anisotropic rectified energy is convex along the same parameter.\\
Tac et al.~\cite{TacSahliCostabalTepole2022NODE} use the same four invariant channels in their polyconvex Neural-ODE architecture and supplement them by positive pairwise mixtures. Introduce the tuple
\begin{equation}\label{eq:implications_neuralOde_invariant_tuple}
	\mathcal{J}(\fF) := \bigl(I_{\fF}(\fF),I_{\cof}(\fF),I_4^{(1)}(\fF),I_4^{(2)}(\fF)\bigr)
\end{equation}
and the mixed channels
\begin{equation}\label{eq:implications_neuralOde_mixed_channels}
	I_{ij}^{\alpha_{ij}}(\fF) := \alpha_{ij}\,\mathcal{J}_i(\fF) + (1-\alpha_{ij})\,\mathcal{J}_j(\fF), \qquad 1 \leq i < j \leq 4, \qquad \alpha_{ij} \in (0,1).
\end{equation}
The resulting strain-energy function has the form
\begin{equation}\label{eq:implications_neuralOde_architecture}
	W_{\mathrm{NODE}}(\fF) := \sum_{i=1}^{4}\psi_i\bigl(\mathcal{J}_i(\fF)\bigr) + \sum_{1 \leq i < j \leq 4}\psi_{ij}\bigl(I_{ij}^{\alpha_{ij}}(\fF)\bigr) + \psi_J(\det\fF),
\end{equation}
where every function $\psi_i$ and $\psi_{ij}$ is convex and nondecreasing~\cite{TacSahliCostabalTepole2022NODE}. Along the shear curve in eq.~\eqref{eq:implications_rectified_anisotropic_curve}, the four basic channels are affine and nondecreasing by eq.~\eqref{eq:implications_rectified_anisotropic_coordinates}. Every mixed channel in eq.~\eqref{eq:implications_neuralOde_mixed_channels} has the same property, and the determinant contribution is constant. Consequently, every energy in eq.~\eqref{eq:implications_neuralOde_architecture} is convex in $r$, whereas the target curve in eq.~\eqref{eq:implications_rectified_anisotropic_target_curve} is strictly concave.\\
Bahmani and Sun~\cite{BahmaniSun2024PNAM} propose a polyconvex neural additive model for incompressible isotropic hyperelasticity of the form
\begin{equation}\label{eq:implications_pnam_architecture}
	W_{\mathrm{PNAM}}(\fF) := \varphi_1\bigl(I_{\fF}(\fF)\bigr) + \varphi_2\bigl(I_{\cof}(\fF)\bigr),
\end{equation}
where the univariate functions $\varphi_1$ and $\varphi_2$ are convex and nondecreasing. The architecture in eq.~\eqref{eq:implications_pnam_architecture} is an additive subclass of the classical isotropic architecture in eq.~\eqref{eq:explicitBarriers_isotropic_architecture}. Since the deformation family in eq.~\eqref{eq:explicitBarriers_isotropic_deformation_family} is isochoric, Proposition~\ref{prop:explicitBarriers_isotropic_nonexpressivity} applies directly to the incompressible PNAM architecture.\\
The subsequent symbolic regression replaces the two univariate functions separately~\cite{BahmaniSun2024PNAM}. If the symbolic replacements remain convex and nondecreasing, the same obstruction applies. Otherwise, polyconvexity is no longer guaranteed by the sufficient conditions underlying the original architecture.
\begin{prop}[Non-expressivity of additive and mixed-channel invariant models]
\label{prop:implications_additive_nonexpressivity}
	The following statements hold.
	\begin{enumerate}[label=\textup{(\roman*)}]
		\item The isotropic rectified architecture in eq.~\eqref{eq:implications_rectified_isotropic_architecture} is not expressive for the class of objective isotropic polyconvex hyperelastic energies.
		\item For two linearly independent fiber directions $\fa_1$ and $\fa_2$, the anisotropic rectified architecture in eq.~\eqref{eq:implications_rectified_anisotropic_architecture} is not expressive for the target class $\mathcal{W}_{\mathrm{C}_{2,\fn}}^{\mathrm{pc}}$ corresponding to the material group in eq.~\eqref{eq:implications_rectified_anisotropic_material_group}.
		\item For the same fiber configuration, the mixed-channel Neural-ODE architecture in eq.~\eqref{eq:implications_neuralOde_architecture} is not expressive for the target class $\mathcal{W}_{\mathrm{C}_{2,\fn}}^{\mathrm{pc}}$.
		\item The PNAM architecture in eq.~\eqref{eq:implications_pnam_architecture} is not expressive for the class of incompressible objective isotropic polyconvex hyperelastic energies.
	\end{enumerate}
\end{prop}
The isotropic Rectification and PNAM assertions follow directly from Proposition~\ref{prop:explicitBarriers_isotropic_nonexpressivity}; the deformation family in eq.~\eqref{eq:explicitBarriers_isotropic_deformation_family} is isochoric and therefore also belongs to the incompressible state space. For the anisotropic Rectification and Neural-ODE architectures, the affine nondecreasing basic and mixed channels imply convexity of every model energy along the curve in eq.~\eqref{eq:implications_rectified_anisotropic_curve}. Together with the strictly concave target curve in eq.~\eqref{eq:implications_rectified_anisotropic_target_curve}, Corollary~\ref{cor:explicitBarriers_concave_curve} proves the remaining assertions, as claimed.

\subsection{Invariant- and coordinate-based PANN architectures}
\label{sec:implications_pann}

Klein et al.~\cite{KleinEtAl2022PolyconvexNN} introduced polyconvex physics-augmented neural networks based either on prescribed anisotropic invariants or directly on the independent minor variables. The invariant-based PANN-I architecture combines objective polyconvex coordinates with a convex isotone neural potential. Related polyconvex architectures subsequently used signed singular values or principal stretches~\cite{GeukenEtAl2025IsotropicUAT,BuganzaTepoleEtAl2025PrincipalStretches}. Further constructions considered modified PANN-I systems and group-transformed coordinate tuples~\cite{KleinEtAl2026LimitationsPolyconvexity,KleinEtAl2026AnisotropicAdvances}. These architectures do not uniformly depend on fixed systems of individually objective nonnegative invariants. The certificates from Section~\ref{sec:explicitBarriers} therefore require a separate analysis for each architecture.\\
The isotropic PANN-I architecture introduced by Klein et al.~\cite{KleinEtAl2022PolyconvexNN} uses the tuple
\begin{equation}\label{eq:implications_pannI_isotropic_tuple}
\mathcal{I}_{\mathrm{PANN-I}}^{\mathrm{iso}}(\fF) := \bigl(I_{\fF}(\fF),I_{\cof}(\fF),\det\fF,-\det\fF\bigr).
\end{equation}
The isotropic coordinates $I_{\fF}$ and $I_{\cof}$ are defined in eq.~\eqref{eq:explicitBarriers_isotropic_invariants}. The associated PANN-I energies have the representation
\begin{equation}\label{eq:implications_pannI_isotropic_energy}
W_{\mathrm{PANN-I}}^{\mathrm{iso}}(\fF) := \Phi_{\mathrm{iso}}\bigl(\mathcal{I}_{\mathrm{PANN-I}}^{\mathrm{iso}}(\fF)\bigr),
\end{equation}
where the function $\Phi_{\mathrm{iso}} : \R^4 \rightarrow \R$ is convex and isotone. The tuple in eq.~\eqref{eq:implications_pannI_isotropic_tuple} coincides with the full coordinate tuple of the classical isotropic system in eq.~\eqref{eq:explicitBarriers_isotropic_system}. Proposition~\ref{prop:explicitBarriers_isotropic_nonexpressivity} therefore applies directly.\\
The transversely isotropic PANN-I architecture uses the extended tuple
\begin{equation}\label{eq:implications_pannI_transverse_tuple}
\mathcal{I}_{\mathrm{PANN-I}}^{\mathrm{ti}}(\fF) := \bigl(I_{\fF},I_{\cof},I_{\fn}^{\fF},I_{\fn}^{\cof},I_{\fF}-I_{\fn}^{\fF},I_{\cof}-I_{\fn}^{\cof},\det,-\det\bigr)(\fF),
\end{equation}
where the axial coordinates $I_{\fn}^{\fF}$ and $I_{\fn}^{\cof}$ are defined in eq.~\eqref{eq:explicitBarriers_transverse_invariants}. The corresponding PANN-I energies have the representation
\begin{equation}\label{eq:implications_pannI_transverse_energy}
W_{\mathrm{PANN-I}}^{\mathrm{ti}}(\fF) := \Phi_{\mathrm{ti}}\bigl(\mathcal{I}_{\mathrm{PANN-I}}^{\mathrm{ti}}(\fF)\bigr),
\end{equation}
where the function $\Phi_{\mathrm{ti}} : \R^8 \rightarrow \R$ is convex and isotone.\\
To examine whether the complementary plane coordinates restore expressivity, set $\fn := \fe_3$ and consider the reparametrized isochoric curve $\fGamma$ defined in eq.~\eqref{eq:explicitBarriers_isotropic_reparametrized_curve}. The identities in eqs.~\eqref{eq:explicitBarriers_isotropic_affine_invariant_curve} and \eqref{eq:explicitBarriers_transverse_invariant_curve} imply
\begin{equation}\label{eq:implications_pannI_transverse_curve}
I_{\fn}^{\fF}(\fGamma(s)) = I_{\fn}^{\cof}(\fGamma(s)) = 1, \qquad \bigl(I_{\fF}-I_{\fn}^{\fF}\bigr)(\fGamma(s)) = \bigl(I_{\cof}-I_{\fn}^{\cof}\bigr)(\fGamma(s)) = s-1.
\end{equation}
Together with the determinant identities along the isochoric curve, eq.~\eqref{eq:implications_pannI_transverse_curve} shows that every component of the complete PANN-I input curve is affine in $s$. The transversely isotropic target $W_{\perp}$ defined in eq.~\eqref{eq:explicitBarriers_transverse_target} satisfies
\begin{equation}\label{eq:implications_pannI_transverse_target_curve}
W_{\perp}(\fGamma(s)) = \eta(s) \quad \text{for all} \quad s > 3.
\end{equation}
The function $\eta$ is strictly concave by eq.~\eqref{eq:explicitBarriers_isotropic_inverse_concavity}. Hence, the complementary plane coordinates in eq.~\eqref{eq:implications_pannI_transverse_tuple} do not remove the concavity obstruction.
\begin{prop}[Non-expressivity of the isotropic and transversely isotropic PANN-I architectures]
\label{prop:implications_pannI_nonexpressivity}
The following statements hold.
\begin{enumerate}[label=\textup{(\roman*)}]
\item The isotropic PANN-I architecture in eq.~\eqref{eq:implications_pannI_isotropic_energy} is not expressive for the class of objective isotropic polyconvex hyperelastic energies.
\item For every material axis $\fn \in S^2$, the transversely isotropic PANN-I architecture in eq.~\eqref{eq:implications_pannI_transverse_energy} is not expressive for the class of objective, polyconvex, and $\mathrm{D}_{\infty,\fn}$-symmetric hyperelastic energies.
\end{enumerate}
\end{prop}
The first assertion follows directly from Proposition~\ref{prop:explicitBarriers_isotropic_nonexpressivity}. For the second assertion, a change of material basis permits the choice $\fn=\fe_3$. Equation~\eqref{eq:implications_pannI_transverse_curve} then yields an affine full input curve, whereas the admissible target in eq.~\eqref{eq:implications_pannI_transverse_target_curve} is strictly concave. Corollary~\ref{cor:explicitBarriers_concave_curve} therefore proves the second assertion, as claimed.\\
The principal-stretch PANN proposed by Tepole et al.~\cite{BuganzaTepoleEtAl2025PrincipalStretches} processes the principal stretches and the associated cofactor stretches separately. Introduce the two spectral blocks
\begin{equation}\label{eq:implications_principalStretch_spectral_blocks}
\boldsymbol{\lambda}(\fF) := \bigl(\lambda_1(\fF),\lambda_2(\fF),\lambda_3(\fF)\bigr), \qquad \widehat{\boldsymbol{\lambda}}(\fF) := \bigl(\lambda_2(\fF)\lambda_3(\fF),\lambda_1(\fF)\lambda_3(\fF),\lambda_1(\fF)\lambda_2(\fF)\bigr).
\end{equation}
The architecture applies convex permutation-invariant scalar functions $g$ and $h$ to the two blocks in eq.~\eqref{eq:implications_principalStretch_spectral_blocks}. The resulting scalar values are supplied to a convex isotone outer function according to the representation
\begin{equation}\label{eq:implications_principalStretch_architecture}
W_{\lambda\text{-PANN}}(\fF) := \Phi\bigl(g(\boldsymbol{\lambda}(\fF)),h(\widehat{\boldsymbol{\lambda}}(\fF)),J,-2J\bigr), \qquad J := \det\fF.
\end{equation}
The determinant coordinates $J$ and $-2J$ permit effective determinant slopes of either sign while retaining isotonicity of the outer function. The reference normalization, stress correction, and prescribed growth contribution of the published architecture are included in the enlarged architecture class considered in Appendix~\ref{apx:implications_principalStretch_certificate}.\\
The separate processing of the two spectral blocks imposes a Jensen inequality which is not required of general isotropic polyconvex energies. More precisely, Appendix~\ref{apx:implications_principalStretch_certificate} constructs three diagonal deformation gradients such that every energy in the enlarged principal-stretch architecture satisfies
\begin{equation}\label{eq:implications_principalStretch_model_inequality}
V(\fF_0) \leq \frac{V(\fF_1)+V(\fF_2)}{2},
\end{equation}
whereas an objective isotropic polyconvex target satisfies the reverse strict inequality. The resulting positive Jensen gap yields an explicit compact-uniform error bound.
\begin{prop}[Non-expressivity of the principal-stretch PANN]
\label{prop:implications_principalStretch_nonexpressivity}
The principal-stretch architecture in eq.~\eqref{eq:implications_principalStretch_architecture}, including the reference normalization, stress correction, and prescribed growth contribution of the published model, is not expressive for the class of objective isotropic polyconvex hyperelastic energies.
\end{prop}
The three-state certificate in Appendix~\ref{apx:implications_principalStretch_certificate} applies to an architecture class which contains the published model. Every energy in this enlarged class satisfies the model inequality in eq.~\eqref{eq:implications_principalStretch_model_inequality}, while the target constructed in eq.~\eqref{eq:arguments_implications_principalStretch_target} possesses the positive Jensen gap in eq.~\eqref{eq:arguments_implications_principalStretch_jensen_gap}, which proves Proposition~\ref{prop:implications_principalStretch_nonexpressivity}, as claimed.\\
The obstruction in Proposition~\ref{prop:implications_principalStretch_nonexpressivity} results from the separate scalar compression of the two spectral blocks. It does not apply to a joint convex representation of the signed spectral variables. Geuken et al.~\cite{GeukenEtAl2025IsotropicUAT} introduced such an architecture and applied an input-convex neural network to the tuple
\begin{equation}\label{eq:implications_signed_singular_value_tuple}
\fb_{\fnu} := \bigl(\nu_1,\nu_2,\nu_3,\nu_1\nu_2,\nu_1\nu_3,\nu_2\nu_3,\nu_1\nu_2\nu_3\bigr).
\end{equation}
Isotropy is imposed on the complete constitutive representation through the signed-permutation action. The individual coordinates in eq.~\eqref{eq:implications_signed_singular_value_tuple} are not separately isotropic, and the convex dependence on the joint tuple is not restricted by coordinatewise monotonicity. The architecture therefore does not factor through a fixed system of separately objective nonnegative invariants of the type considered in Section~\ref{sec:explicitBarriers}. The universal approximation result of Geuken et al.~\cite{GeukenEtAl2025IsotropicUAT} provides the corresponding positive isotropic comparison.\\
Klein et al.~\cite{KleinEtAl2026AnisotropicAdvances} proposed a coordinate-based PANN-C construction for finite material symmetry groups. The construction starts from the fourteen-dimensional triclinic tuple
\begin{equation}\label{eq:implications_pannC_triclinic_tuple}
\mathcal{I}_{\mathrm{tri}}^{14}(\fF) := \bigl(I_1^{\fC}(\fF),\ldots,I_6^{\fC}(\fF),I_1^{\fG}(\fF),\ldots,I_6^{\fG}(\fF),\det\fF,-\det\fF\bigr),
\end{equation}
where the twelve directional coordinates are defined in eq.~\eqref{eq:explicitBarriers_triclinic_invariants}. For a finite material symmetry group $\symmetrygroup \subseteq \SO$, the group-symmetrized energy has the representation
\begin{equation}\label{eq:implications_pannC_architecture}
W_{\mathrm{PANN-C}}^{\symmetrygroup}(\fF) := \frac{1}{|\symmetrygroup|}\sum_{\fR\in\symmetrygroup}\Phi\bigl(\mathcal{I}_{\mathrm{tri}}^{14}(\fF\fR)\bigr),
\end{equation}
where the same convex isotone function $\Phi : \R^{14} \rightarrow \R$ is used for every material rotation. The group average in eq.~\eqref{eq:implications_pannC_architecture} enforces the prescribed finite material symmetry. The collection of transformed tuples contains more information than the single untransformed triclinic tuple. Proposition~\ref{prop:explicitBarriers_triclinic_nonexpressivity} therefore does not apply directly.\\
The published construction was specialized to cubic material behavior by selecting the proper cubic rotation group $\mathrm{O}$. For this specialization, Appendix~\ref{apx:implications_pannC_certificate} constructs two isochoric deformation gradients $\fF_1,\fF_2 \in \GLp$ satisfying the componentwise branch orders
\begin{equation}\label{eq:implications_pannC_coordinate_order}
\mathcal{I}_{\mathrm{tri}}^{14}(\fF_1\fR) \leq \mathcal{I}_{\mathrm{tri}}^{14}(\fF_2\fR) \quad \text{for all} \quad \fR \in \mathrm{O}.
\end{equation}
Isotonicity of the shared function $\Phi$ transfers the order in eq.~\eqref{eq:implications_pannC_coordinate_order} to every branch of the group average. Hence, every model energy in the cubic PANN-C architecture satisfies
\begin{equation}\label{eq:implications_pannC_model_order}
W_{\mathrm{PANN-C}}^{\mathrm{O}}(\fF_1) \leq W_{\mathrm{PANN-C}}^{\mathrm{O}}(\fF_2).
\end{equation}
Consider the cubic target energy
\begin{equation}\label{eq:implications_pannC_target}
W_{\mathrm{cub}}(\fF) := \max_{\fR\in\mathrm{O}}\left\|\fF\fR\begin{bmatrix}1\\2\\3\end{bmatrix}\right\|.
\end{equation}
Up to the factor $\sqrt{14}$, it is the maximal line stretch of the unit direction $[1,2,3]^T/\sqrt{14}$ over its cubic orbit. The energy in eq.~\eqref{eq:implications_pannC_target} is objective, $\mathrm{O}$-symmetric, and convex in $\fF$, and therefore polyconvex. Exact evaluation at the two states constructed in Appendix~\ref{apx:implications_pannC_certificate} yields the reverse strict order
\begin{equation}\label{eq:implications_pannC_target_order}
W_{\mathrm{cub}}(\fF_1) > W_{\mathrm{cub}}(\fF_2).
\end{equation}
\begin{prop}[Non-expressivity of the cubic PANN-C architecture]
\label{prop:implications_pannC_nonexpressivity}
The PANN-C architecture in eq.~\eqref{eq:implications_pannC_architecture} with the proper cubic material group $\symmetrygroup=\mathrm{O}$ is not expressive for the class of objective cubic polyconvex hyperelastic energies.
\end{prop}
The model order in eq.~\eqref{eq:implications_pannC_model_order} and the reverse target order in eq.~\eqref{eq:implications_pannC_target_order} satisfy the order certificate in eq.~\eqref{eq:explicitBarriers_order_error_lower_bound}. This proves Proposition~\ref{prop:implications_pannC_nonexpressivity}, as claimed. The assertion concerns the cubic specialization of the group-symmetrized construction and does not imply non-expressivity for every finite material symmetry group.\\
The direct-minor model of Klein et al.~\cite{KleinEtAl2022PolyconvexNN} instead uses the complete minor tuple $(\fF,\cof\fF,\det\fF)$ and is not subject to the information and order obstructions caused by the fixed scalar coordinate systems investigated above. In the published implementation, frame indifference was addressed through rotational data augmentation rather than imposed as an exact architectural identity. The resulting model class therefore did not enforce objectivity for every choice of its parameters. The direct-minor construction avoids the present fixed-coordinate obstruction, but its approximation properties under an additional exact objectivity constraint require a separate analysis.


\section{Conclusions}
\label{sec:conclusions}

The development of a computational methodology commonly passes through an exploratory phase in which new formulations are proposed and tested, followed by a consolidation phase in which their approximation properties and failure mechanisms are identified. Polyconvex neural constitutive modeling has reached this second stage. A growing number of architectures satisfy objectivity, material symmetry, and polyconvexity by construction~\cite{KleinEtAl2022PolyconvexNN,ChenGuilleminot2022Rectification,TacSahliCostabalTepole2022NODE}. Group-symmetrized constructions extend these guarantees to finite material groups~\cite{KleinEtAl2026AnisotropicAdvances}. Their ability to approximate the complete corresponding classes of mechanically admissible material laws, however, cannot be inferred from these structural properties.\\
This distinction is relevant whenever a trained constitutive model does not reproduce the available data. The discrepancy may result from insufficient data, an unsuccessful optimization, an inadequate network parametrization, or an intrinsic restriction of the architecture. The present work isolates the last mechanism. For the classical invariant systems and the published invariant-based architectures considered above, there are objective, material-symmetric, and polyconvex strain-energy functions which cannot be approximated arbitrarily well on compact subsets. The resulting positive approximation error constitutes an \textbf{intrinsic learning gap}: \emph{No enlargement of the training dataset, increase of the network width, or improvement of the optimization procedure can recover a target response which lies outside the closure of the architecture.} The joint signed-spectral architecture of Geuken et al.~\cite{GeukenEtAl2025IsotropicUAT} and the target-adaptive Procrustes construction~\cite{Schneider2026UniversalInvariants} belong to different model classes and are not covered by these negative results.
\\
The certificates developed here permit this learning gap to be identified constructively. A finite invariant system or constitutive architecture induces specific Jensen inequalities and coordinate orders. An admissible target which reverses one of these relations yields a positive compact-uniform error bound on a finite set of deformation states. Orbit separation alone is therefore not sufficient. A coordinate system may distinguish all relevant constitutive states and nevertheless impose additional restrictions through the required convex-isotone dependence. Guaranteed polyconvexity and constitutive expressivity are distinct properties of the complete material model.\\
The non-smoothness of the explicit target energies is not responsible for the identified gaps. The counterexamples persist under admissible smoothing of their convex lifts. For continuously differentiable targets, a positive stored-energy error further implies a positive lower bound for the approximation of the first Piola--Kirchhoff stress on a suitable compact control region. The obstruction consequently concerns the constitutive response and cannot be removed by replacing the explicit target with a smooth material law.\\
The present findings do not show that convex neural representations are intrinsically restrictive. The limitation arises from the prescribed coordinates and from the compression of their constitutive information before the convex neural potential is applied. The joint signed-singular-value architecture retains the coupled spectral variables and provides a positive isotropic approximation result~\cite{WiedemannPeter2026IsotropicPolyconvexity,GeukenEtAl2025IsotropicUAT}. Target-adaptive Procrustes systems retain the relevant joint minor information through an energy-dependent finite selection of polyconvex invariants~\cite{Schneider2026UniversalInvariants}. These constructions show that convexity itself is not the source of the learning gap.\\
A similar consolidation has shaped the finite element method. Early element formulations revealed numerical pathologies such as locking and deficiencies of incompatible-mode constructions. Their analysis led to patch tests, robustness criteria, mixed formulations, and improved element designs rather than to an abandonment of the finite element principle~\cite{WilsonEtAl1973IncompatibleModes,IbrahimbegovicWilson1991IncompatibleModes,BabuskaSuri1992Locking}. The same development is required for structure-preserving neural constitutive models. Mechanical admissibility must remain a design requirement, but it must be complemented by an analysis of approximation power. When a constitutive fit fails, the architecture should make it possible to distinguish an optimization error from an intrinsic learning gap. The certificates introduced here provide such a diagnostic for the investigated models and may guide the construction of the next generation of objective, material-symmetric, polyconvex, and expressive constitutive architectures.\\
The present results concern the concrete invariant systems and architecture classes examined above. They do not establish non-expressivity of every prescribed finite polyconvex coordinate system. Whether such systems can be universally expressive under more general architectural assumptions, and which structural conditions separate positive constructions from unavoidable learning gaps, is the subject of ongoing work.

\section*{Acknowledgements}

The author thanks K.~A.~Kalina and F.~Damma{\ss} for insightful discussions on polyconvex constitutive modeling.

\section*{Statements and Declarations}

\subsection*{Funding}

This work was funded by the European Union through the European Research Council under the Horizon Europe programme (ERC Starting Grant BeyondRVE, grant agreement No.~101040238). Views and opinions expressed are, however, those of the author only and do not necessarily reflect those of the European Union or the European Research Council Executive Agency. Neither the European Union nor the granting authority can be held responsible for them.

\subsection*{Competing interests} 

The author declares no competing interests. 

\subsection*{Author contributions} 

The author conceived the study, developed the mathematical analysis, verified the results, and wrote the manuscript.

\subsection*{Data availability} 

No datasets were generated or analyzed during the current study.

\subsection*{Declaration of generative AI and AI-assisted technologies in the writing process} 

During the preparation of this manuscript, the author used Microsoft Copilot to support exploratory analysis, literature searches, and language editing. The author reviewed and verified the resulting text, mathematical arguments, and references and takes full responsibility for the manuscript.


\appendix

\section{Arguments for Section~\ref{sec:explicitBarriers}} 
\label{apx:explicitBarriers}

\subsection{Arguments for Lemma~\ref{lem:explicitBarriers_barycentric_error_bound}}
\label{apx:explicitBarriers_barycentric_error_bound}

Let $\Phi : \R^{N+2} \rightarrow \R$ be an arbitrary convex isotone function and abbreviate its approximation error on the three deformation states by
\begin{equation}\label{eq:arguments_explicitBarriers_approximation_error}
	e_{\Phi} := \max_{i = 1,2,3}\left|W(\fF_i)-W_{\Phi}(\fF_i)\right|.
\end{equation}
Isotonicity of the outer constitutive function and the componentwise barycentric inequality in eq.~\eqref{eq:explicitBarriers_jensen_coordinate_condition} imply the estimate
\begin{equation}\label{eq:arguments_explicitBarriers_isotone_estimate}
	W_{\Phi}(\fF_1) \leq \Phi\bigl(\lambda\,\mathcal{Z}_N(\fF_2)+(1-\lambda)\,\mathcal{Z}_N(\fF_3)\bigr).
\end{equation}
Convexity of the outer constitutive function subsequently leads to the bound
\begin{equation}\label{eq:arguments_explicitBarriers_convex_estimate}
	W_{\Phi}(\fF_1) \leq \lambda\,W_{\Phi}(\fF_2)+(1-\lambda)\,W_{\Phi}(\fF_3).
\end{equation}
The definition in eq.~\eqref{eq:arguments_explicitBarriers_approximation_error} and the triangle inequality yield
\begin{equation}\label{eq:arguments_explicitBarriers_target_estimates}
	W(\fF_1) \leq W_{\Phi}(\fF_1)+e_{\Phi}, \qquad W_{\Phi}(\fF_i) \leq W(\fF_i)+e_{\Phi}, \quad i = 2,3.
\end{equation}
Combining the estimates in eqs.~\eqref{eq:arguments_explicitBarriers_convex_estimate} and \eqref{eq:arguments_explicitBarriers_target_estimates} results in the inequality
\begin{equation}\label{eq:arguments_explicitBarriers_barycentric_error}
	W(\fF_1)-\lambda\,W(\fF_2)-(1-\lambda)\,W(\fF_3) \leq 2\,e_{\Phi}.
\end{equation}
The outer constitutive function $\Phi$ was arbitrary. Taking the infimum over all convex isotone functions in eq.~\eqref{eq:arguments_explicitBarriers_barycentric_error} and using the definition in eq.~\eqref{eq:explicitBarriers_compact_approximation_error} proves the estimate in eq.~\eqref{eq:explicitBarriers_barycentric_error_bound}, as claimed.

\subsection{Arguments for Proposition~\ref{prop:explicitBarriers_smooth_stress}}
\label{apx:explicitBarriers_smooth_stress}

By the constitutive setting and the structure-preserving lift result of Schneider~\cite[Section~2.1 and Proposition~2.1]{Schneider2026UniversalInvariants}, the target  energy $W$ admits a finite convex lift $\widehat W:\mathcal{D} \rightarrow \R$ to the minor domain \eqref{eq:explicitBarriers_minor_domain}, which may be selected objective and $\symmetrygroup$-invariant. Global approximation of finite-valued convex functions on open convex subsets of finite-dimensional spaces provides real-analytic convex functions $\widehat W_k : \mathcal{D} \rightarrow \R$ which converge locally uniformly to $\widehat W$~\cite{Azagra2013GlobalApproximation}. Averaging these approximations over the spatial and material symmetry groups preserves analyticity and convexity and establishes the prescribed symmetries. The corresponding physical energies are defined by the identities 
\begin{equation}\label{eq:arguments_explicitBarriers_smooth_targets} 
	W_k := \widehat W_k\circ\mathcal{M} \quad \text{with} \quad \mathcal{M}(\fF) := (\fF,\cof\fF,\det\fF). 
\end{equation} 
Every energy $W_k : \GLp \rightarrow \R$ is analytic, objective, $\symmetrygroup$-symmetric, and polyconvex, and the sequence converges locally uniformly to $W$.
The definition of the approximation error leads to the estimate
\begin{equation}\label{eq:arguments_explicitBarriers_smoothing_bound}
	\mathcal{E}_{\mathcal{I}_N}(W_k;K) \geq \mathcal{E}_{\mathcal{I}_N}(W;K)-\|W_k-W\|_{C^0(K)}.
\end{equation}
The strict positivity in eq.~\eqref{eq:explicitBarriers_positive_c0_error} and the uniform convergence show that the left-hand side of eq.~\eqref{eq:arguments_explicitBarriers_smoothing_bound} is positive for every sufficiently large index $k$. Selecting one such energy proves the first assertion.\\
For the second assertion, fix a reference state $\fF_\ast\in\GLp$. Since the compact set $K$ is contained in the open set $\GLp$, there are finitely many closed balls $\overline B_{r_j}(\fF_j)\Subset\GLp$, $j=1,\ldots,m$, whose interiors cover $K$. The set $\GLp$ is path-connected. Hence, every center $\fF_j$ may be connected to the reference point $\fF_\ast$ by a piecewise continuously differentiable path $\fGamma_j\subseteq\GLp$ of finite length $L_j$. Define the compact control region
\begin{equation}\label{eq:arguments_explicitBarriers_control_region}
	K^+ := \bigcup_{j=1}^{m}\bigl(\overline B_{r_j}(\fF_j)\cup\fGamma_j\bigr)
\end{equation}
and the finite constant
\begin{equation}\label{eq:arguments_explicitBarriers_uniform_path_length}
	L := \max_{1\leq j\leq m}(r_j+L_j).
\end{equation}
Every state $\fF\in K$ can then be connected to $\fF_\ast$ by a piecewise continuously differentiable path in $K^+$ of length at most $L$.\\
Let $W_\Phi \in C^1(K^+)$ be an arbitrary architecture energy. Addition of a constant to the outer constitutive function preserves convexity and isotonicity. Hence, the normalized architecture energy defined by
\begin{equation}\label{eq:arguments_explicitBarriers_reference_normalization}
	\widetilde W_\Phi(\fF) := W_\Phi(\fF) + W(\fF_\ast) - W_\Phi(\fF_\ast)
\end{equation}
belongs to the same architecture, possesses the same first Piola--Kirchhoff stress as $W_\Phi$, and agrees with the target energy at the reference state. For every state $\fF \in K$, let $\fGamma_{\fF} : [0,1] \rightarrow K^+$ denote one of the piecewise continuously differentiable paths constructed above, parametrized from $\fF_\ast$ to $\fF$. The fundamental theorem for line integrals yields the identity
\begin{equation}\label{eq:arguments_explicitBarriers_path_integration}
	W(\fF) - \widetilde W_\Phi(\fF) = \int_0^1 \bigl[D_{\fF}W(\fGamma_{\fF}(s)) - D_{\fF}W_\Phi(\fGamma_{\fF}(s))\bigr] : \fGamma_{\fF}'(s) \,\mathrm{d}s.
\end{equation}
The common bound $L$ for the path lengths leads to the estimate
\begin{equation}\label{eq:arguments_explicitBarriers_energy_stress_bound}
	\|W-\widetilde W_\Phi\|_{C^0(K)} \leq L \max_{\fF \in K^+}\|D_{\fF}W(\fF) - D_{\fF}W_\Phi(\fF)\|.
\end{equation}
Since the normalized energy belongs to the same architecture, the definition in eq.~\eqref{eq:explicitBarriers_compact_approximation_error} and the estimate in eq.~\eqref{eq:arguments_explicitBarriers_energy_stress_bound} imply the bound
\begin{equation}\label{eq:arguments_explicitBarriers_stress_lower_bound}
	\mathcal{E}_{\mathcal{I}_N}(W;K) \leq L \max_{\fF \in K^+}\|D_{\fF}W(\fF) - D_{\fF}W_\Phi(\fF)\|.
\end{equation}
The architecture energy $W_\Phi$ was arbitrary. Taking the infimum in eq.~\eqref{eq:arguments_explicitBarriers_stress_lower_bound} and using the strict positivity in eq.~\eqref{eq:explicitBarriers_positive_c0_error} proves the assertion in eq.~\eqref{eq:explicitBarriers_stress_error_lower_bound}, as claimed.

\subsection{Certificate for the triclinic system}
\label{apx:explicitBarriers_triclinic_certificate}

Consider the symmetric tensors
\begin{equation}\label{eq:arguments_explicitBarriers_triclinic_states}
	\fC_1 :=
	\begin{pmatrix}
		\frac{799}{100} & -3 & \frac{463}{2000}\\
		-3 & \frac{25889}{5000} & \frac{1679}{1000}\\
		\frac{463}{2000} & \frac{1679}{1000} & \frac{453}{500}
	\end{pmatrix},
	\qquad
	\fC_2 :=
	\begin{pmatrix}
		8 & 3 & 3\\
		3 & \frac{1067}{200} & 3\\
		3 & 3 & \frac{1404180499799}{673600000000}
	\end{pmatrix}.
\end{equation}
Their leading principal minors are
\begin{equation}\label{eq:arguments_explicitBarriers_triclinic_principal_minors}
	\left(\frac{799}{100},\frac{16185311}{500000},\frac{83880499799}{20000000000}\right)
	\quad \text{and} \quad
	\left(8,\frac{842}{25},\frac{83880499799}{20000000000}\right),
\end{equation}
respectively. Sylvester's criterion therefore shows that both tensors are positive definite. Moreover, they satisfy
\begin{equation}\label{eq:arguments_explicitBarriers_triclinic_determinants}
	\det\fC_1 = \det\fC_2 = \frac{83880499799}{20000000000}.
\end{equation}
For the material directions in eq.~\eqref{eq:explicitBarriers_triclinic_material_directions}, direct evaluation yields
\begin{equation}\label{eq:arguments_explicitBarriers_triclinic_c_projection_differences}
	\begin{aligned}
		\left(\fu_i\cdot(\fC_2-\fC_1)\fu_i\right)_{i=1}^{6}
		=\biggl(&
		\frac{1}{100},
		\frac{393}{2500},
		\frac{793898899799}{673600000000},\\
		&
		\frac{15209}{2500},
		\frac{4530358099799}{1347200000000},
		\frac{2679440019799}{1347200000000}
		\biggr).
	\end{aligned}
\end{equation}
Similarly, the cofactor projections satisfy
\begin{equation}\label{eq:arguments_explicitBarriers_triclinic_g_projection_differences}
	\begin{aligned}
		\left(\fu_i\cdot(\cof\fC_2-\cof\fC_1)\fu_i\right)_{i=1}^{6}
		=\biggl(&
		\frac{33578583109533}{134720000000000},
		\frac{41374219249}{84200000000},
		\frac{654689}{500000},\\
		&
		\frac{2654584709133}{269440000000000},
		\frac{2687206277533}{269440000000000},
		\frac{1699010849}{168400000000}
		\biggr).
	\end{aligned}
\end{equation}
All entries in eqs.~\eqref{eq:arguments_explicitBarriers_triclinic_c_projection_differences} and \eqref{eq:arguments_explicitBarriers_triclinic_g_projection_differences} are strictly positive. Finally, the target direction in eq.~\eqref{eq:explicitBarriers_triclinic_target_direction} satisfies
\begin{equation}\label{eq:arguments_explicitBarriers_triclinic_target_difference}
	\fu_{\ast}\cdot(\fC_1-\fC_2)\fu_{\ast} = \frac{14791}{2500} > 0.
\end{equation}
The relations in eqs.~\eqref{eq:arguments_explicitBarriers_triclinic_determinants}--\eqref{eq:arguments_explicitBarriers_triclinic_target_difference} verify the claims in eqs.~\eqref{eq:explicitBarriers_triclinic_coordinate_order}--\eqref{eq:explicitBarriers_triclinic_reversed_target_order}, as claimed.

\section{Certificates for Section~\ref{sec:implications_pann}}
\label{apx:implications_pann}

\subsection{Certificate for the principal-stretch PANN}
\label{apx:implications_principalStretch_certificate}

The principal-stretch PANN of Tepole et al.~\cite{BuganzaTepoleEtAl2025PrincipalStretches} separately processes the principal stretches and the cofactor stretches through convex symmetric scalar functions. We consider the enlarged architecture class $\mathcal{A}_{\lambda\text{-PANN}}$ consisting of the energies
\begin{equation}\label{eq:arguments_implications_principalStretch_architecture_class}
	V(\fF) := \Phi\bigl(g(\boldsymbol{\lambda}(\fF)),h(\widehat{\boldsymbol{\lambda}}(\fF)),J(\fF),-2J(\fF)\bigr)+\ell(\boldsymbol{\lambda}(\fF))+\gamma(J(\fF))+c, \quad \fF \in \GLp,
\end{equation}
where the functions $g,h : \R^3\rightarrow\R$ are convex and symmetric, the function $\Phi : \R^4\rightarrow\R$ is convex and isotone, the function $\ell : \R^3\rightarrow\R$ is affine and permutation invariant, the function $\gamma : \R_{>0}\rightarrow\R$ is convex, and $c\in\R$. The principal-stretch and cofactor-stretch vectors are
\begin{equation}\label{eq:arguments_implications_principalStretch_spectral_blocks}
	\boldsymbol{\lambda}(\fF) := \bigl(\lambda_1(\fF),\lambda_2(\fF),\lambda_3(\fF)\bigr), \qquad \widehat{\boldsymbol{\lambda}}(\fF) := \bigl(\lambda_2\lambda_3,\lambda_1\lambda_3,\lambda_1\lambda_2\bigr),
\end{equation}
and the determinant variable is
\begin{equation}\label{eq:arguments_implications_principalStretch_determinant_variable}
	J(\fF) := \det\fF.
\end{equation}
The architecture class in eq.~\eqref{eq:arguments_implications_principalStretch_architecture_class} contains the reference normalization, affine stress-normalization term, and prescribed growth contribution of the published architecture~\cite{BuganzaTepoleEtAl2025PrincipalStretches}. Its compact-uniform approximation error is defined by
\begin{equation}\label{eq:arguments_implications_principalStretch_approximation_error}
	\mathcal{E}_{\lambda\text{-PANN}}(W;K) := \inf_{V\in\mathcal{A}_{\lambda\text{-PANN}}}\sup_{\fF\in K}|W(\fF)-V(\fF)|.
\end{equation}
We first derive a Jensen inequality satisfied by every energy in the architecture class. Consider the principal-stretch vectors
\begin{equation}\label{eq:arguments_implications_principalStretch_states}
	\boldsymbol{\lambda}_0 := \left(2,\frac{13}{4},\frac{21}{4}\right), \qquad \boldsymbol{\lambda}_1 := \left(\frac{3}{4},\frac{7}{2},4\right), \qquad \boldsymbol{\lambda}_2 := \left(\frac{11}{4},3,7\right),
\end{equation}
and define the corresponding diagonal deformation gradients by
\begin{equation}\label{eq:arguments_implications_principalStretch_deformation_gradients}
	\fF_i := \operatorname{diag}(\boldsymbol{\lambda}_i), \qquad i=0,1,2.
\end{equation}
For a vector $\boldsymbol{\lambda}\in\R^3$, introduce the associated cofactor-stretch vector
\begin{equation}\label{eq:arguments_implications_principalStretch_cofactor_map}
	\widehat{\boldsymbol{\lambda}} := \left(\lambda_2\lambda_3,\lambda_1\lambda_3,\lambda_1\lambda_2\right).
\end{equation}
Evaluation of the definition in eq.~\eqref{eq:arguments_implications_principalStretch_cofactor_map} leads to
\begin{equation}\label{eq:arguments_implications_principalStretch_cofactor_states}
	\widehat{\boldsymbol{\lambda}}_0 = \left(\frac{273}{16},\frac{21}{2},\frac{13}{2}\right), \qquad \widehat{\boldsymbol{\lambda}}_1 = \left(14,3,\frac{21}{8}\right), \qquad \widehat{\boldsymbol{\lambda}}_2 = \left(21,\frac{77}{4},\frac{33}{4}\right).
\end{equation}
The corresponding determinants satisfy
\begin{equation}\label{eq:arguments_implications_principalStretch_determinants}
	J_0=\frac{273}{8}, \qquad J_1=\frac{21}{2}, \qquad J_2=\frac{231}{4}, \qquad J_0=\frac{J_1+J_2}{2}.
\end{equation}
Let $x_{[1]}\geq x_{[2]}\geq x_{[3]}$ denote the decreasing rearrangement of a vector $\fx\in\R^3$, and let $\fx^\downarrow$ denote the corresponding rearranged vector. The principal stretches in eq.~\eqref{eq:arguments_implications_principalStretch_states} satisfy
\begin{equation}\label{eq:arguments_implications_principalStretch_majorization}
	\lambda_{0,[1]}=\frac{21}{4}<\frac{11}{2}, \qquad \lambda_{0,[1]}+\lambda_{0,[2]}=\frac{17}{2}<\frac{35}{4}, \qquad \sum_{j=1}^3\lambda_{0,j}=\frac{1}{2}\sum_{j=1}^3\bigl(\lambda_{1,j}+\lambda_{2,j}\bigr)=\frac{21}{2}.
\end{equation}
The right-hand sides of the first two inequalities in eq.~\eqref{eq:arguments_implications_principalStretch_majorization} are the corresponding partial sums of the arithmetic mean of the decreasing rearrangements of $\boldsymbol{\lambda}_1$ and $\boldsymbol{\lambda}_2$. Hence, the relations in eq.~\eqref{eq:arguments_implications_principalStretch_majorization} establish the majorization relation
\begin{equation}\label{eq:arguments_implications_principalStretch_majorization_relation}
	\boldsymbol{\lambda}_0 \prec \frac{\boldsymbol{\lambda}_1^\downarrow+\boldsymbol{\lambda}_2^\downarrow}{2},
\end{equation}
which implies that the vector $\boldsymbol{\lambda}_0$ is a convex combination of permutations of the vector
\begin{equation}\label{eq:arguments_implications_principalStretch_mean_vector}
	\frac{\boldsymbol{\lambda}_1^\downarrow+\boldsymbol{\lambda}_2^\downarrow}{2}.
\end{equation}
Convexity and permutation invariance of the function $g$ therefore lead to the bound
\begin{equation}\label{eq:arguments_implications_principalStretch_majorization_estimate}
	g(\boldsymbol{\lambda}_0)
	\leq
	g\left(\frac{\boldsymbol{\lambda}_1^\downarrow+\boldsymbol{\lambda}_2^\downarrow}{2}\right).
\end{equation}
A further application of convexity and symmetry yields the inequality
\begin{equation}\label{eq:arguments_implications_principalStretch_inner_jensen}
	g(\boldsymbol{\lambda}_0)
	\leq
	\frac{g(\boldsymbol{\lambda}_1^\downarrow)+g(\boldsymbol{\lambda}_2^\downarrow)}{2}
	=
	\frac{g(\boldsymbol{\lambda}_1)+g(\boldsymbol{\lambda}_2)}{2}.
\end{equation}
The cofactor stretches satisfy the analogous relations
\begin{equation}\label{eq:arguments_implications_principalStretch_cofactor_majorization}
	\widehat{\lambda}_{0,[1]}=\frac{273}{16}<\frac{35}{2}, \qquad \widehat{\lambda}_{0,[1]}+\widehat{\lambda}_{0,[2]}=\frac{441}{16}<\frac{229}{8}, \qquad \sum_{j=1}^3\widehat{\lambda}_{0,j}=\frac{1}{2}\sum_{j=1}^3\bigl(\widehat{\lambda}_{1,j}+\widehat{\lambda}_{2,j}\bigr)=\frac{545}{16}.
\end{equation}
Consequently, the cofactor-stretch vectors satisfy the condition
\begin{equation}\label{eq:arguments_implications_principalStretch_cofactor_majorization_relation}
	\widehat{\boldsymbol{\lambda}}_0 \prec \frac{\widehat{\boldsymbol{\lambda}}_1^\downarrow+\widehat{\boldsymbol{\lambda}}_2^\downarrow}{2},
\end{equation}
and convexity and symmetry of the function $h$ yield the inequality
\begin{equation}\label{eq:arguments_implications_principalStretch_cofactor_jensen}
	h(\widehat{\boldsymbol{\lambda}}_0)\leq h\left(\frac{\widehat{\boldsymbol{\lambda}}_1^\downarrow+\widehat{\boldsymbol{\lambda}}_2^\downarrow}{2}\right)\leq\frac{h(\widehat{\boldsymbol{\lambda}}_1)+h(\widehat{\boldsymbol{\lambda}}_2)}{2}.
\end{equation}
Abbreviate the scalar spectral values by
\begin{equation}\label{eq:arguments_implications_principalStretch_scalar_spectral_values}
	u_i := g(\boldsymbol{\lambda}_i), \qquad v_i := h(\widehat{\boldsymbol{\lambda}}_i), \qquad i=0,1,2.
\end{equation}
Equations~\eqref{eq:arguments_implications_principalStretch_inner_jensen} and \eqref{eq:arguments_implications_principalStretch_cofactor_jensen} imply the bounds
\begin{equation}\label{eq:arguments_implications_principalStretch_scalar_jensen}
	u_0\leq\frac{u_1+u_2}{2}, \qquad v_0\leq\frac{v_1+v_2}{2}.
\end{equation}
Together with the determinant identities
\begin{equation}\label{eq:arguments_implications_principalStretch_determinant_jensen}
	J_0=\frac{J_1+J_2}{2}, \qquad -2J_0=\frac{-2J_1-2J_2}{2},
\end{equation}
isotonicity in the first two arguments and convexity of the function $\Phi$ lead to the estimate
\begin{equation}\label{eq:arguments_implications_principalStretch_outer_jensen}
	\Phi(u_0,v_0,J_0,-2J_0)\leq\frac{\Phi(u_1,v_1,J_1,-2J_1)+\Phi(u_2,v_2,J_2,-2J_2)}{2}.
\end{equation}
Every permutation-invariant affine function of the principal stretches has the representation
\begin{equation}\label{eq:arguments_implications_principalStretch_affine_correction}
	\ell(\boldsymbol{\lambda})=c_0+c_1(\lambda_1+\lambda_2+\lambda_3)
\end{equation}
with real coefficients $c_0,c_1$. Indeed, writing $\ell(\boldsymbol{\lambda}) = c_0+\boldsymbol{c}\cdot\boldsymbol{\lambda}$, invariance under the transpositions of the three coordinates implies that all components of $\boldsymbol{c}$ coincide.\\
The sum identity in eq.~\eqref{eq:arguments_implications_principalStretch_majorization} shows that the Jensen gap of the function $\ell$ vanishes. Convexity of the function $\gamma$ and the first identity in eq.~\eqref{eq:arguments_implications_principalStretch_determinant_jensen} imply the estimate
\begin{equation}\label{eq:arguments_implications_principalStretch_growth_jensen}
	\gamma(J_0)\leq\frac{\gamma(J_1)+\gamma(J_2)}{2}.
\end{equation}
Hence, every energy $V\in\mathcal{A}_{\lambda\text{-PANN}}$ satisfies the model inequality
\begin{equation}\label{eq:arguments_implications_principalStretch_model_jensen}
	V(\fF_0)\leq\frac{V(\fF_1)+V(\fF_2)}{2}.
\end{equation}
It remains to construct an isotropic polyconvex target which reverses the model inequality in eq.~\eqref{eq:arguments_implications_principalStretch_model_jensen}. For a vector $\boldsymbol{\nu}\in\R^3$, define
\begin{equation}\label{eq:arguments_implications_principalStretch_sharp_map}
	\boldsymbol{\nu}^{\#} := (\nu_2\nu_3,\nu_1\nu_3,\nu_1\nu_2).
\end{equation}
For every permutation matrix $\fP$, let $\fP^\#$ denote the unique permutation matrix satisfying the condition
\begin{equation}\label{eq:arguments_implications_principalStretch_induced_permutation}
	(\fP\boldsymbol{\nu})^\#=\fP^\#\boldsymbol{\nu}^\# \quad \text{for all} \quad \boldsymbol{\nu}\in\R^3.
\end{equation}
For every sign vector $\boldsymbol{\varepsilon}\in\{-1,1\}^3$, define the induced cofactor sign vector by
\begin{equation}\label{eq:arguments_implications_principalStretch_induced_signs}
	\boldsymbol{\varepsilon}^\# := (\varepsilon_2\varepsilon_3,\varepsilon_1\varepsilon_3,\varepsilon_1\varepsilon_2).
\end{equation}
Introduce the signed-permutation parameter set
\begin{equation}\label{eq:arguments_implications_principalStretch_signed_permutation_parameters}
	\mathfrak{G}_3^+ := \bigl\{(\fP,\boldsymbol{\varepsilon}) \mid \fP\in\mathfrak{S}_3,\ \boldsymbol{\varepsilon}\in\{-1,1\}^3,\ \varepsilon_1\varepsilon_2\varepsilon_3=1\bigr\},
\end{equation}
where $\mathfrak{S}_3$ denotes the set of permutation matrices. The induced coupled action on the two spectral blocks is
\begin{equation}\label{eq:arguments_implications_principalStretch_coupled_action}
	\rho_{\fP,\boldsymbol{\varepsilon}}(\boldsymbol{\nu},\boldsymbol{\eta}) := \left(\boldsymbol{\varepsilon}\odot\fP\boldsymbol{\nu},\boldsymbol{\varepsilon}^\#\odot\fP^\#\boldsymbol{\eta}\right).
\end{equation}
The definitions in eqs.~\eqref{eq:arguments_implications_principalStretch_sharp_map}--\eqref{eq:arguments_implications_principalStretch_coupled_action} imply the physical coupling identity
\begin{equation}\label{eq:arguments_implications_principalStretch_physical_coupling}
	\boldsymbol{\varepsilon}^\#\odot\fP^\#\boldsymbol{\nu}^\#=\bigl(\boldsymbol{\varepsilon}\odot\fP\boldsymbol{\nu}\bigr)^\#.
\end{equation}
Set
\begin{equation}\label{eq:arguments_implications_principalStretch_target_parameters}
	\fa := (3,-2,3), \qquad \fb := (3,1,2),
\end{equation}
and define the reduced target lift by
\begin{equation}\label{eq:arguments_implications_principalStretch_target_lift}
	\widehat W_\ast : \R^3\times\R^3\times\R\rightarrow\R, \qquad \widehat W_\ast(\boldsymbol{\nu},\boldsymbol{\eta},J) := \max_{(\fP,\boldsymbol{\varepsilon})\in\mathfrak{G}_3^+}\left\{\fa\cdot(\boldsymbol{\varepsilon}\odot\fP\boldsymbol{\nu})+\fb\cdot(\boldsymbol{\varepsilon}^\#\odot\fP^\#\boldsymbol{\eta})\right\}.
\end{equation}
The lift in eq.~\eqref{eq:arguments_implications_principalStretch_target_lift} is a maximum of finitely many affine functions and therefore is convex. Its definition is invariant under the coupled signed-permutation action in eq.~\eqref{eq:arguments_implications_principalStretch_coupled_action}. Define the physical target by
\begin{equation}\label{eq:arguments_implications_principalStretch_target}
	W_\ast(\fF) := \widehat W_\ast\bigl(\boldsymbol{\nu}(\fF),\boldsymbol{\nu}(\fF)^\#,\det\fF\bigr),
\end{equation}
where $\boldsymbol{\nu}(\fF)$ is any vector of signed singular values of the deformation gradient. The coupled invariance of the lift makes the definition in eq.~\eqref{eq:arguments_implications_principalStretch_target} independent of this choice. The characterization of isotropic polyconvex functions by Wiedemann and Peter shows that the target energy $W_\ast$ is objective, isotropic, and polyconvex~\cite{WiedemannPeter2026IsotropicPolyconvexity}.\\
Exact evaluation of the $24$ branches in eq.~\eqref{eq:arguments_implications_principalStretch_target_lift} at the states in eq.~\eqref{eq:arguments_implications_principalStretch_deformation_gradients} yields
\begin{equation}\label{eq:arguments_implications_principalStretch_target_values}
	W_\ast(\fF_0)=\frac{1439}{16}, \qquad W_\ast(\fF_1)=\frac{115}{2}, \qquad W_\ast(\fF_2)=122.
\end{equation}
The positive identity branch is the unique maximizer at every state. The corresponding second-largest branch values are
\begin{equation}\label{eq:arguments_implications_principalStretch_second_branch_values}
	\frac{1343}{16}, \qquad \frac{443}{8}, \qquad \frac{479}{4}.
\end{equation}
The target values in eq.~\eqref{eq:arguments_implications_principalStretch_target_values} possess the positive Jensen gap
\begin{equation}\label{eq:arguments_implications_principalStretch_jensen_gap}
	\Delta_\lambda := W_\ast(\fF_0)-\frac{W_\ast(\fF_1)+W_\ast(\fF_2)}{2}=\frac{3}{16}>0.
\end{equation}
Every energy in the architecture class satisfies the opposite inequality in eq.~\eqref{eq:arguments_implications_principalStretch_model_jensen}. The elementary barycentric estimate consequently leads to the lower bound
\begin{equation}\label{eq:arguments_implications_principalStretch_error_lower_bound}
	\mathcal{E}_{\lambda\text{-PANN}}\bigl(W_\ast;\{\fF_0,\fF_1,\fF_2\}\bigr)\geq\frac{\Delta_\lambda}{2}=\frac{3}{32}>0,
\end{equation}
as claimed.

\subsection{Certificate for Proposition~\ref{prop:implications_pannC_nonexpressivity}}
\label{apx:implications_pannC_certificate}

Consider the symmetric tensors
\begin{equation}\label{eq:arguments_implications_pannC_states}
	\fC_1 := \begin{pmatrix}\frac{1}{5}&\frac{4}{5}&-\frac{1}{5}\\ \frac{4}{5}&12&-\frac{47}{10}\\ -\frac{1}{5}&-\frac{47}{10}&\frac{2197}{880}\end{pmatrix}, \qquad \fC_2 := \begin{pmatrix}\frac{3}{10}&\frac{4}{5}&\frac{8}{5}\\ \frac{4}{5}&\frac{25}{2}&-\frac{2}{5}\\ \frac{8}{5}&-\frac{2}{5}&\frac{17036}{1555}\end{pmatrix}.
\end{equation}
Their leading principal minors are
\begin{equation}\label{eq:arguments_implications_pannC_principal_minors}
	\left(\frac{1}{5},\frac{44}{25},1\right) \quad \text{and} \quad \left(\frac{3}{10},\frac{311}{100},1\right),
\end{equation}
respectively. Thus, both tensors are positive definite and satisfy
\begin{equation}\label{eq:arguments_implications_pannC_determinants}
	\det\fC_1=\det\fC_2=1.
\end{equation}
Define the corresponding deformation gradients by
\begin{equation}\label{eq:arguments_implications_pannC_deformation_gradients}
	\fF_1 := \fC_1^{1/2}, \qquad \fF_2 := \fC_2^{1/2}.
\end{equation}
The proper cubic rotation group generates, modulo signs, the nine material directions
\begin{equation}\label{eq:arguments_implications_pannC_directions}
	\mathcal{D}_{\mathrm{O}} := \left\{\fe_1,\fe_2,\fe_3,\frac{\fe_1\pm\fe_2}{\sqrt{2}},\frac{\fe_1\pm\fe_3}{\sqrt{2}},\frac{\fe_2\pm\fe_3}{\sqrt{2}}\right\}.
\end{equation}
Direct evaluation of the quadratic forms yields
\begin{equation}\label{eq:arguments_implications_pannC_c_projection_margin}
	\min_{\fq\in\mathcal{D}_{\mathrm{O}}}\fq\cdot(\fC_2-\fC_1)\fq=\frac{1}{10}>0
\end{equation}
and
\begin{equation}\label{eq:arguments_implications_pannC_cofactor_projection_margin}
	\min_{\fq\in\mathcal{D}_{\mathrm{O}}}\fq\cdot(\cof\fC_2-\cof\fC_1)\fq=\frac{516393}{2736800}>0.
\end{equation}
The identities in eqs.~\eqref{eq:arguments_implications_pannC_determinants}, \eqref{eq:arguments_implications_pannC_c_projection_margin}, and \eqref{eq:arguments_implications_pannC_cofactor_projection_margin} verify the coordinate order in eq.~\eqref{eq:implications_pannC_coordinate_order}.\\
For the cubic target in eq.~\eqref{eq:implications_pannC_target}, maximization over the proper cubic rotation group leads to
\begin{equation}\label{eq:arguments_implications_pannC_target_values}
	W_{\mathrm{cub}}(\fF_1)^2=\frac{39641}{220}, \qquad W_{\mathrm{cub}}(\fF_2)^2=\frac{50700}{311}.
\end{equation}
The exact comparison
\begin{equation}\label{eq:arguments_implications_pannC_target_comparison}
	\frac{39641}{220}-\frac{50700}{311} = \frac{1174351}{68420}>0.
\end{equation}
verifies the reverse target order in eq.~\eqref{eq:implications_pannC_target_order}, as claimed.

\bibliographystyle{ieeetr}
{\footnotesize\bibliography{literature}}

\end{document}

%% file: commands.tex
\newcommand{\R}{\mathds{R}}

\newcommand{\fa}{\bm{a}}
\newcommand{\fb}{\bm{b}}

\newcommand{\fe}{\bm{e}}

\newcommand{\fn}{\bm{n}}

\newcommand{\fq}{\bm{q}}

\newcommand{\fu}{\bm{u}}

\newcommand{\fx}{\bm{x}}
\newcommand{\fy}{\bm{y}}

\newcommand{\fC}{\bm{C}}

\newcommand{\fF}{\bm{F}}

\newcommand{\fG}{\bm{G}}
\newcommand{\fH}{\bm{H}}
\newcommand{\fI}{\bm{I}}

\newcommand{\fM}{\bm{M}}

\newcommand{\fP}{\bm{P}}

\newcommand{\fR}{\bm{R}}

\newcommand{\fnu}{\bm{\nu}}
\newcommand{\fGamma}{\bm{\Gamma}}
